\documentclass[a4paper,11pt]{article}
\pdfoutput=1
\usepackage{jcappub}

\usepackage{tikz,xcolor,hyperref}
\usepackage{amsmath, amssymb, amsthm, graphicx, epsfig, fancyhdr,e psfig, slashed}
\usepackage[normalem]{ulem}
\usepackage{tikzsymbols}
\usepackage{natbib}
\usepackage{float}
\usepackage{orcidlink}
\usepackage[normalem]{ulem}
\usepackage{cancel}
\usepackage{listings}
\usepackage{bm}
\usepackage{booktabs}
\usepackage{latexsym}
\usepackage{subfig}
\usepackage{amsfonts}
\usepackage{bigints}
\usepackage{braket}
\usepackage{indent first}
\usepackage{multirow}
\usepackage{blindtext}
\usepackage{titlesec}
\useunder{\uline}{\ul}{}
 \usepackage{environ}
\usepackage{mathtools}
\usepackage{placeins}
\usepackage{relsize}

\usepackage{xcolor}

\newcommand{\gs}{g_\star}
\newcommand{\gss}{g_{\star s}}
\newcommand{\Trh}{T_\text{rh}}
\newcommand{\arh}{a_\text{rh}}
\newcommand{\Tmax}{T_\text{max}}
\newcommand{\rR}{\rho_R}
\newcommand{\rp}{\rho_\phi}

\newcommand{\ogw}{\Omega_\text{GW}}

\newcommand{\DNeff}{\Delta N_\text{eff}}

\newcommand{\fmax}{f_\text{max}}

\newcommand{\aend}{a_\text{end}}

\newcommand{\rend}{\rho_\text{end}}
\newcommand{\Hend}{H_\text{end}}
\newcommand{\xis}{\xi_S}
\newcommand{\xih}{\xi_h}
\newcommand{\rGW}{\rho_\text{GW}}

\begin{document}
\title{Gravitational production of Dark Radiation during Reheating}
\author[a]{Basabendu Barman\,\orcidlink{0000-0003-0374-7655}\,,}
\emailAdd{basabendu.b@srmap.edu.in}
\author[b]{Kousik Loho\,\orcidlink{0000-0001-6330-9505}\,,}
\emailAdd{kousikloho@hri.res.in}
\author[c]{and Óscar Zapata\,\orcidlink{0000-0001-5533-4014}}
\emailAdd{oalberto.zapata@udea.edu.co}
\affiliation[a]{\,\,Department of Physics, School of Engineering and Sciences, SRM University-AP, Amaravati 522240, India}
\affiliation[b]{\,\,Regional Centre for Accelerator-based Particle Physics, Harish-Chandra Research Institute, Chhatnag Road, Jhunsi, Prayagraj 211019, India}
\affiliation[c]{\,\,Instituto de Física, Universidad de Antioquia\\Calle 70 \# 52-21, Apartado Aéreo 1226, Medellín, Colombia}
\abstract{We study the perturbative production of dark radiation (DR) of different spins, via exchange of a massless graviton as well as through their explicit coupling to gravity during reheating after inflation. Assuming reheating occurs in a monomial inflaton potential, we derive bounds on the reheating temperature from current and future CMB measurements, considering purely gravitational production of both DR and the Standard Model radiation bath. We find that minimal gravitational reheating is strongly disfavoured by the overproduction of scalar and graviton DR and inflationary primordial gravitational waves, while non-minimal couplings can substantially relax these constraints.}
\begin{flushright}
\small{HRI-RECAPP-2026-10}
\end{flushright}
\maketitle
\section{Introduction}
\label{sec:intro}
The successful description of the early Universe within the standard cosmological framework is based on a thermal bath of Standard Model (SM) particles, supplemented by a (cold) dark matter (DM) component whose nature remains unknown. While the observed DM abundance provides compelling evidence for physics beyond the SM, the dark sector need not be restricted to non-relativistic matter. Additional relativistic degrees of freedom may also be present in the early Universe, forming a dark radiation (DR) component that is effectively decoupled from the SM plasma. Its presence can be probed through measurements of the effective number of relativistic species, $N_{\rm eff}$. The quantity $N_{\rm eff}$ provides a convenient parametrization of the total radiation energy density beyond photons. In the standard cosmological scenario, the three active neutrino species give rise to $N_\text{eff}^\text{SM} = 3.044$~\cite{Dodelson:1992km, Hannestad:1995rs, Dolgov:1997mb, Mangano:2005cc, deSalas:2016ztq, EscuderoAbenza:2020cmq, Akita:2020szl, Froustey:2020mcq, Bennett:2020zkv}, where the small deviation from 3 accounts for non-instantaneous neutrino decoupling and finite-temperature effects. Any additional relativistic component can be parametrized through $N_{\rm eff}=N_{\rm eff}^{\rm SM}+\Delta N_{\rm eff}$, where $\Delta N_{\rm eff}$ quantifies the excess radiation energy density relative to that carried by a single neutrino species. Importantly, $\DNeff$ does not always imply the existence of additional neutrinos. A new relativistic species, such as a light scalar, axion-like particle, dark gauge boson, can also contribute to $\DNeff$. The origin of such a DR component is an important question in the context of early Universe cosmology. Conventional production mechanisms generally rely on interactions between the dark and visible sectors, such as freeze-in processes or the decay of a heavier particle (see, for example, Refs.~\cite{Escudero:2018mvt,Abazajian:2019oqj,Luo:2020sho,Luo:2020fdt,EscuderoAbenza:2020cmq,Ghosh:2022fws,Bleau:2023fsj,Esseili:2023ldf,Haque:2023yra,Ghoshal:2023phi,Ghosh:2024cxi,Borah:2025fkd,Nakayama:2025xkn,EscuderoAbenza:2026dqx}). However, gravitational interactions provide a particularly minimal possibility for populating a hidden relativistic sector. Since gravity couples universally to the energy-momentum tensor, relativistic particles can in principle be produced from the SM thermal bath even when the dark sector has no direct renormalizable interaction with the SM. This mechanism is especially appealing for scenarios in which the dark sector is otherwise completely secluded from the visible sector.

On the other hand, inflation provides an explanation for several puzzles of the early Universe, such as the horizon and flatness problems~\cite{Guth:1980zm,Linde:1981mu}. In its simplest realization, inflation is driven by a single, slowly rolling scalar field with an approximately flat potential that dominates the energy density of the early Universe. The flatness of the potential is characterized by the so-called slow-roll parameters~\cite{Baumann:2022mni}, which are directly related to the cosmological observables inferred from the cosmic microwave background (CMB). During inflation, any pre-existing matter and radiation are strongly diluted, making a subsequent reheating phase necessary to populate the Universe with radiation. As shown, for example, in Refs.~\cite{Clery:2021bwz,Haque:2022kez,Clery:2022wib,Barman:2022qgt,Haque:2023zhb}, gravitational interactions alone can provide an efficient mechanism for reheating the Universe after inflation, even in the absence of any explicit inflaton-SM coupling. Importantly, reheating is responsible not only for generating the matter that makes up our Universe, but also for producing cosmic relics such as photons and neutrinos. It may also play a crucial role in the production of DM, DR, gravitational waves (GWs), as well as in generating the observed matter–antimatter asymmetry of the Universe through baryogenesis.

Motivated by these considerations, in this work we study the production of DR alongside the SM bath, during reheating through purely gravitational interactions. We include both thermally and non-thermally produced DR of different spins, considering their minimal as well as non-minimal interactions with gravity. We systematically treat perturbative production of DR in the background of an oscillating inflaton condensate, and include possible sources of DR pair production, mediated entirely by gravity. Our analysis thus connects the microscopic gravitational interactions of a hidden relativistic sector with the pre-BBN non-standard cosmological history and its imprints on CMB observations.

The paper is organized as follows. The gravitational reheating mechanism is elaborated in Sec.~\ref{sec:reheating}. The production of DR during reheating is discussed in Sec.~\ref{sec:DR}. We present our numerical results in Sec.~\ref{sec:result}. Finally, we conclude in Sec.~\ref{sec:conc}.
\section{Gravitational reheating after inflation}
\label{sec:reheating}
A purely gravitational production of both the SM and DR fields can be realized by expanding the metric around flat spacetime as: $g_{\mu \nu}\simeq \eta_{\mu \nu}+\kappa\,h_{\mu \nu}$, where $h_{\mu\nu}\ll\eta_{\mu\nu}$ is the rank-2 tensorial graviton field, and $\kappa=2/M_P$ is the gravitational interaction strength. The resulting gravitational interactions are then given by~\cite{Choi:1994ax,Holstein:2006bh}
\begin{align}
\sqrt{-g}\,\mathcal{L}_{\rm int}= -\frac{1}{M_P}\,h_{\mu \nu}\,\left(T^{\mu \nu}_{\rm SM}+T^{\mu \nu}_\phi + T^{\mu \nu}_{X} \right) \,,
\label{Eq:lagrangian}
\end{align}
where $\phi$ is the inflaton, and $X$ is the DR candidate. The corresponding canonical energy--momentum tensors for DR fields are given by~\cite{Holstein:2006bh,Clery:2021bwz,Clery:2023mjo},
\begin{align}
T_X^{\mu\nu}=
\begin{dcases}
\partial^{\mu}S\,\partial^{\nu}S- \eta^{\mu\nu}\,\frac{1}{2}\,\partial^{\alpha}S\,\partial_{\alpha}S\,, & \text{spin-0}\,,
\\[12pt]
\frac{i}{4}\left[\bar{\psi}\gamma^{\mu}\overset{\leftrightarrow}{\partial^{\nu}}\psi+\bar{\psi}\gamma^{\nu}\overset{\leftrightarrow}{\partial^{\mu}}\psi\right]
-\frac{i}{2}\,\eta^{\mu\nu}\,\bar{\psi}\gamma^{\alpha}\overset{\leftrightarrow}{\partial_{\alpha}}\psi\,,& \text{spin-1/2}\,,
\\[12pt]
-\frac{1}{2}\!\left[V_{\alpha}{}^{\mu}\,V^{\alpha\nu}+ V_{\alpha}{}^{\nu}\,V^{\alpha\mu}- \frac{1}{2}\,\eta^{\mu\nu}\,V^{\alpha\beta}\,V_{\alpha\beta}\right]\,,& \text{spin-1}\,,
\end{dcases}
\end{align}
where for the spin-1 DR field we have considered the kinetic mixing term to be absent.

Following the single-field inflationary paradigm, the energy density of the Universe at the end of inflation is dominated by the energy density of a real scalar field $\phi$. For the scalar field potential $V(\phi)$,  without loss of generality, we will assume that $V(\phi)$ is among the class of $\alpha$-attractor T-models~\cite{Kallosh:2013hoa}\footnote{Such models are naturally realized in no-scale supergravity scenarios~\cite{Ellis:2013nxa,Ellis:2013xoa,Kallosh:2013yoa}.},
\begin{equation}
V(\phi)=\lambda\,M_P^{4}\,\left|\sqrt{6} \tanh\left(\frac{\phi}{\sqrt{6} M_P}\right)\right|^k\,,
\label{eq:Vphi}
\end{equation}
which can be expanded about the origin,
\begin{align}\label{Eq:potmin}
& V(\phi)= \lambda\,M_P^4\, \left(\frac{\phi}{M_P}\right)^k\,,&\phi\ll M_P \, .
\end{align}
The overall scale of the potential parameterized by the coupling $\lambda\simeq 18\pi^2 A_S/\left(6^{k/2}\,N_\star^2\right)$ is determined from the amplitude of the CMB power spectrum $\ln(10^{10}A_S)=3.044$~\cite{Planck:2018jri} and the number of e-folds $N_\star$ measured from the end of inflation to the time when the pivot scale $\mathbb{K}_\star=0.05~{\rm Mpc}^{-1}$ exits the horizon\footnote{Detailed discussion about inflationary predictions of attractor models in the light of ACT data~\cite{AtacamaCosmologyTelescope:2025blo,AtacamaCosmologyTelescope:2025nti} can be found, for example, in ~\cite{Haque:2025uri,Ellis:2025zrf}.}. Throughout our numerical analysis, we adopt $N_\star=55$.

In order to track the evolution of the inflaton $(\rp)$ and radiation $(\rR)$ energy densities, we solve the following set of coupled BEQs,
\begin{align}
    &\frac{d\rho_\phi}{dt} + 3H\,(1+w_\phi)\, \rho_\phi = -(1+w_\phi)\,\Gamma_\phi\, \rho_\phi\,,\label{eq:BErhop}\\
    &\frac{d\rho_R}{dt} + 4H\, \rho_R = + (1+w_\phi)\,\Gamma_\phi\, \rho_\phi\,,
    \label{eq:BErhoR}
\end{align}
where
\begin{align}\label{eq:hub1}
H = \sqrt{\frac{\rho_\phi+\rR}{3\,M_P^2}}\simeq\sqrt{\frac{\rho_\phi}{3\,M_P^2}}\,,
\end{align}
is the Hubble parameter during inflaton-dominated reheating.
We define $w_\phi\equiv \langle p_\phi\rangle/\langle\rho_\phi\rangle=(k-2)/(k+2)$~\cite{Garcia:2020wiy,Ahmed:2020fhc} as the time-averaged general equation of state (EoS) parameter for the background, where $p_\phi$ is the pressure of the background fluid. Here, $\Gamma_\phi$ denotes the inflaton decay rate, characterizing the transfer of energy from the inflaton condensate to the radiation bath. The corresponding energy-transfer rate density is $Q_\phi\equiv (1+w_\phi)\,\Gamma_\phi\,\rp$.  As during major part of the reheating, the total energy density of the Universe is dominated by the inflaton, the expansion rate corresponding to the term $3\,H\,(1+w_\phi)\,\rho_\phi$ dominates over $Q_\phi$ in Eq.~\eqref{eq:BErhop}. It is then possible to solve Eq.~\eqref{eq:BErhop} analytically, obtaining
\begin{equation}
\rho_\phi(a) \simeq \rho_{\rm end}\,\left(\frac{a_{\rm end}}{a} \right)^\frac{6\,k}{k+2}\,,
\label{eq:rhoPh}
\end{equation}
with corresponding Hubble rate
\begin{align}\label{eq:hubble}
& H(a)\simeq H_{\rm end}\,\left(\frac{a_{\rm end}}{a} \right)^\frac{3\,k}{k+2}\,.
\end{align}
Here, $\rho_{\rm end}$ denotes the energy density at the
end of inflation, defined by the condition $\epsilon_H=1$,
where $\epsilon_H=-\dot{H}/H^2$. For a canonical inflaton
field, this condition implies
$\dot{\phi}_{\rm end}^2=V(\phi_{\rm end})$, and hence
\begin{align}\label{eq:rho-end}
& \rend=\frac{3}{2}\,V(\phi_{\rm end})\,.
\end{align}
The value of the inflaton field at the end of inflation can be found from the condition $\epsilon_H\simeq 1$~\cite{Garcia:2020wiy,Baumann:2022mni},
\begin{align}\label{eq:phi-end}
&\phi_{\rm end}\simeq \sqrt{\frac{3}{8}}\,M_P\,\log \left(\frac{1}{2}+\frac{k}{3}\,\left[k+\sqrt{k^2+3}\right]\right)\,.
\end{align}
\begin{table}[htb!]
\centering
\renewcommand{\arraystretch}{1.6}
\setlength{\tabcolsep}{12pt}
\large
\begin{tabular}{c|ccccc}
\toprule
\boldmath$k$
& \boldmath$\alpha_k^h$
& \boldmath$\alpha_k^{\xi_h}$
& \boldmath$\alpha_k^S$
& \boldmath$\alpha_k^{\mathcal{G}}$
& \boldmath$\alpha_k^{\xi_S}$ \\
\hline\hline
6  & 0.000193 & $\alpha_k^h\,(1-6\,\xi_h)^2$
   & 0.00004825 & 0.0000965 & $\alpha_k^S\,(1-6\,\xi_S)^2$ \\
8  & 0.000528 & $\alpha_k^h\,(1-6\,\xi_h)^2$
   & 0.00013200 & 0.0002640 & $\alpha_k^S\,(1-6\,\xi_S)^2$ \\
10 & 0.000965 & $\alpha_k^h\,(1-6\,\xi_h)^2$
   & 0.00024125 & 0.0004825 & $\alpha_k^S\,(1-6\,\xi_S)^2$ \\
12 & 0.001443 & $\alpha_k^h\,(1-6\,\xi_h)^2$
   & 0.00036075 & 0.0007215 & $\alpha_k^S\,(1-6\,\xi_S)^2$ \\
14 & 0.001923 & $\alpha_k^h\,(1-6\,\xi_h)^2$
   & 0.00048075 & 0.0009615 & $\alpha_k^S\,(1-6\,\xi_S)^2$ \\
16 & 0.002385 & $\alpha_k^h\,(1-6\,\xi_h)^2$
   & 0.00059625 & 0.0011925 & $\alpha_k^S\,(1-6\,\xi_S)^2$ \\
18 & 0.002819 & $\alpha_k^h\,(1-6\,\xi_h)^2$
   & 0.00070475 & 0.0014095 & $\alpha_k^S\,(1-6\,\xi_S)^2$ \\
20 & 0.003222 & $\alpha_k^h\,(1-6\,\xi_h)^2$
   & 0.00080550 & 0.0016110 & $\alpha_k^S\,(1-6\,\xi_S)^2$ \\
\bottomrule
\end{tabular}
\caption{Coefficients entering the energy production rates from inflaton condensate scattering for different values of $k$ (see Eqs.~\eqref{eq:ratephik}, \eqref{ratexi}, \eqref{eq:rate-inf-min}, \eqref{eq:rate-inf-grav}, and \eqref{eq:rate-inf-xis}). The minimal Higgs production coefficients  $\alpha_k^h$ agree with Ref.~\cite{Co:2022bgh}. For non-minimal couplings, we retain the interference between the minimal and non-minimal contributions.}
\label{tab:alpha-k-all}
\end{table}

In the minimal gravitational reheating scenario, the production rate of radiation from inflaton scattering, via $s$-channel exchange of gravitons is given by~\cite{Clery:2021bwz, Clery:2022wib, Co:2022bgh},
\begin{equation}   (1+w_\phi)\,\Gamma_\phi\, \rho_\phi\simeq \frac{\rho_{\phi}^2}{4\,\pi M_P^4} \sum_{n=1}^{\infty}  2n\omega|{\mathcal{P}}^k_{2n}|^2\equiv\alpha_k^h\,M_P^5\,\left(\frac{\rho_{\phi}}{M_P^4}\right)^{\frac{5k-2}{2k}}\,,
\label{eq:ratephik}
\end{equation}
where the numerical values of $\alpha_k^h$ for different (even) values of $k$ are reported in Tab.~\ref{tab:alpha-k-all}. Details of the numerical implementation for calculating these coefficients can be found in Appendix~\ref{app:alpha}. In evaluating the interaction rate, the inflaton is treated as an oscillating classical field, which is parametrized as
\begin{align}    \label{Eq:oscillation}
&\phi(t)= \phi_0(t)\times\mathcal{P}(t) = \phi_0(t)\sum_{n=-\infty}^{\infty}\,{\cal P}_n\,e^{-in \omega t}\,,
\end{align}
where $\phi_0(t)$ is the  slowly-varying (w.r.t. the time scale of the oscillations) envelope function defined by the following condition:
\begin{align}
& \rho_{\phi}=V(\phi_0)=\lambda\,M_P^4\,\left(\frac{\phi_0}{M_P}\right)^k\,,
\end{align}
and $\mathcal{P}_n$ is the $n^{\rm th}$ Fourier coefficient of the field itself. We also expand the potential energy in terms of the Fourier modes as~\cite{Ichikawa:2008ne,Kainulainen:2016vzv,Clery:2021bwz,Co:2022bgh,Garcia:2020wiy,Ahmed:2022qeh}
\begin{align}\label{eq:Vphfourier}
V(\phi)=V(\phi_0)\sum_{n=-\infty}^{\infty} {\cal P}_n^ke^{-in \omega t}
=\rho_\phi\sum_{n = -\infty}^{\infty} {\cal P}_n^ke^{-in \omega t}\,,
\end{align}
where the frequency of oscillations of $\phi$ field reads~\cite{Garcia:2020wiy},
\begin{equation}
\label{eq:angfrequency}
\omega=m_\phi \sqrt{\frac{\pi k}{2(k-1)}}\,\frac{\Gamma(\frac{1}{2}+\frac{1}{k})}{\Gamma(\frac{1}{k})}\,,
\end{equation}
with
\begin{align}
m_\phi^2=\frac{\partial^2V(\phi)}{\partial\phi^2}\Bigg|_{\phi=\phi_0}=\lambda\,M_P^2\,k\,(k-1)\,\left(\frac{\phi_0}{M_P}\right)^{k-2}\,.
\end{align}
Note that, $\mathcal P^k_{2n}$ in Eq.~\eqref{eq:ratephik} is the $2n^{\rm th}$ Fourier coefficient of the potential energy. The subscript $2n$ picks the harmonic at frequency $2n\omega$. Since for even $k$ the potential is even under $\phi\to-\phi$, hence only even harmonics are non-zero. Consequently, the sums run over $\mathcal P^k_{2n}$.

By solving Eq.~\eqref{eq:BErhoR}, using the Eq.~\eqref{eq:rhoPh} together with the interaction rate~\eqref{eq:ratephik}, one obtains the radiation energy density as, \begin{align}
    \rho_R(a) \simeq\sqrt{3}\,\alpha_k^h\,M_P^4\, \left(\frac{k+2}{8k-14}\right) \left(\frac{\rho_{\rm end}}{M_P^4}\right)^{\frac{2k-1}{k}} \left(\frac{a_{\rm end}}{a}\right)^4\left[1-\left(\frac{a_{\rm end}}{a}\right)^{\frac{8k-14}{k+2}}\right]\,.
    \label{eq:rhoR}
\end{align}
From the above equation it is easy to note that during reheating ($\aend\ll a\ll\arh$),  the temperature evolves as (see Eq.~\eqref{eq:rhoR})
\begin{align}
& T(a)=\Trh\,\left(\frac{\arh}{a}\right)\,\left[\frac{1-(\aend/a)^\frac{8k-14}{k+2}}{1-(\aend/\arh)^\frac{8k-14}{k+2}}\right]^{1/4}\,.
\end{align}
Considering the thermalization of the bath particles is instantaneous, temperature of the SM plasma at the end of reheating can be evaluated as
\begin{align}\label{eq:grav-trh}
& \Trh^4\simeq\frac{30}{\pi^2\,\gs(\Trh)}\, M_P^4\,\left(\frac{\rend}{M_P^4}\right)^{\frac{4k-7}{k-4}}\,\left(\frac{\alpha_k^h\,\sqrt{3}\,(k+2)}{8k-14}\right)^\frac{3k}{k-4}\,,
\end{align}
where $\gs(\Trh)$ is the relativistic degrees of freedom associated with the radiation energy density at the end of reheating, and we have assumed $\left(\aend/\arh\right)^\frac{8k-14}{k+2}\ll1$. It is worth noting that the above expression becomes singular for $k=4$. This is expected because, for $k=4$, both $\rp$ and $\rR$ scale as $\sim a^{-4}$, so the radiation energy density never overtakes the inflaton energy density and reheating cannot be completed. Therefore, the gravitational reheating scenario requires $k>4$. However, for $k=8$, we find, $\Trh\simeq 3.4\times10^{-2}\,\text{MeV}< T_{\rm BBN}$. Thus, requiring $\Trh\gtrsim T_{\rm BBN}\simeq 4$ MeV implies that one must have $k>8$ in the minimal gravitational reheating set-up. The temperature of the thermal bath during reheating, however, can be significantly higher than $\Trh$, since reheating proceeds non-instantaneously. In particular, the maximum temperature reached by the thermal bath is,
\begin{align}\label{eq:min-Tmax}
\Tmax^4\simeq\frac{5\sqrt{3}}{\pi^2\,\gs(T_{\max})}\,
\alpha_k^h\,M_P^4\,\left(\frac{\rho_{\rm end}}{M_P^4}\right)^{\frac{2k-1}{k}}\,\left(
\frac{k+2}{2k-1}\right)\,\left(\frac{2k+4}{6k-3}\right)^{\frac{2k+4}{4k-7}}\,,
\end{align}
which is attained at the scale factor
\begin{align}
a_{\rm max}=\aend\,\left(\frac{6k-3}{2k+4}
\right)^\frac{k+2}{8k-14}\,,
\end{align}
obtained by maximizing Eq.~\eqref{eq:rhoR}. For $k=8$, in the minimal gravitational reheating case, the maximum temperature turns out to be $\Tmax\sim7.5\times10^{11}$ GeV.
\section{Dark radiation during gravitational reheating}
\label{sec:DR}
The aim of this section is to explore the purely gravitational pair-production of DR during reheating. Analogous to the production of the SM radiation, we consider both minimal and non-minimal gravitational channels for producing DR, either from the thermal bath or through scattering of the inflaton condensate.
\subsection{Dark radiation quantification}
The effective number of neutrino species, $N_\text{eff}$, is defined through the total radiation energy density in the late universe, evaluated at a photon temperature $T_{\DNeff}$, as
\begin{equation}
    \rho_\text{rad}(T_{\DNeff}) = \rho_\gamma + \rho_\nu + \rho_X
    = \left[1 + \frac78 \left(\frac{T_\nu}{T_\gamma}\right)^4 N_\text{eff}\right]
    \rho_\gamma(T_{\DNeff})\,,
\end{equation}
where $\rho_\gamma$, $\rho_\nu$, and $\rho_X$ denote the energy densities of photons, SM neutrinos, and DR, respectively. Here, we use the standard neutrino-to-photon temperature ratio after electron–positron annihilation,
\begin{equation}
    \frac{T_\nu}{T_\gamma} = \left(\frac{4}{11}\right)^{1/3}.
\end{equation}
The temperature $T_{\DNeff}$ specifies the epoch at which $N_\text{eff}$ is evaluated. In particular, observational constraints on $\DNeff$ are available from both Big Bang nucleosynthesis (BBN) and the cosmic microwave background (CMB), corresponding to $T_{\DNeff}=T_\text{BBN}$ and $T_{\DNeff}=T_\text{CMB}$, respectively, with $T_\text{CMB}$ denoting the photon temperature at decoupling. In the SM, taking into account the non-instantaneous decoupling of neutrinos, the predicted value is: $N_\text{eff}^\text{SM} = 3.044$~\cite{Dodelson:1992km, Hannestad:1995rs, Dolgov:1997mb, Mangano:2005cc, deSalas:2016ztq, EscuderoAbenza:2020cmq, Akita:2020szl, Froustey:2020mcq, Bennett:2020zkv}. Any additional radiation component, such as a stochastic GW background, therefore contributes an excess
\begin{equation} \label{eq:DNeff}
    \DNeff \equiv N_\text{eff} - N_\text{eff}^\text{SM}
    = \frac87 \left(\frac{11}{4}\right)^\frac43
    \frac{\rho_X(T_{\DNeff})}{\rho_\gamma(T_{\DNeff})}\,.
\end{equation}
\begin{table}[htb!]
\centering
\renewcommand{\arraystretch}{1.4}
\setlength{\tabcolsep}{12pt}
\begin{tabular}{lcc}
\toprule
Dataset & $\Delta N_{\rm eff}$ \\
\midrule\midrule
\multicolumn{3}{l}{\textit{Current}}
\\
Planck+BAO~\cite{Aghanim:2018eyz} & $-0.05 \pm 0.17$  \\
LBT $Y_p$+Planck~\cite{Yeh:2026pil} & $-0.079 \pm 0.085$ &  \\
Planck+ACT+SPT (PAS)~\cite{Calabrese:2025mpn,Camphuis:2025zrb} & $-0.15 \pm 0.12$   \\
PAS+DESI~\cite{Calabrese:2025mpn,AbdulKarim:2025alk} & $-0.03 \pm 0.11$ &  \\
PAS+DESI+BBN~\cite{Goldstein:2026iuu} & $-0.054 \pm 0.070$   \\
\midrule
\multicolumn{3}{l}{\textit{Future (forecast)}} \\
Simons Observatory~\cite{Ade:2018sbj} & $\sigma \sim 0.07$--$0.10$   \\
CMB-S4~\cite{CMB-S4:2016ple} & $<0.06$ (95\% CL)   \\
CMB-HD~\cite{Sehgal:2019ewc} & $\sigma \sim 0.014$--$0.03$  \\
\bottomrule
\end{tabular}
\caption{$\Delta N_{\rm eff}$ constraints: current (measured) vs.\ future (forecasted $1\sigma$/95\% CL, fiducial $\Delta N_{\rm eff}=0$). Combined Planck, ACT, and SPT CMB likelihood is denoted as CMB-PAS~\cite{Goldstein:2026iuu}.}
\label{tab:dNeff}
\end{table}
Using entropy conservation to relate the energy density of the extra radiation at $T_{\DNeff}$ to that at the reheating temperature $\Trh$, this can be written as,
\begin{equation} \label{eq:DNeff_rh}
    \DNeff
    = \frac87
    \left(\frac{11}{4}
    \frac{\gss(T_{\DNeff})}{\gss(\Trh)}\right)^{4/3}
    \frac{\gs(\Trh)}{2}
    \frac{\rho_X(\Trh)}{\rR(\Trh)}\,.
\end{equation}
Here,
\begin{align}
&    \rR(T) = \frac{\pi^2}{30}\,\gs(T)\,T^4, &
    s(T) = \frac{2\pi^2}{45}\,\gss(T)\,T^3\,,
\end{align}
are the SM radiation energy density and entropy density, where $\gs(T)$ and $\gss(T)$ denote the corresponding numbers of relativistic degrees of freedom. During reheating, DR can be produced both minimally and non-minimally either from the radiation bath (thermal) or from the scattering of the inflaton condensate (non-thermal), both contributing to $\rho_X$.

There are several present bounds and future experimental projections on $\DNeff$, as summarized in Tab.~\ref{tab:dNeff}. The table summarizes constraints on the excess effective number of relativistic species, $\DNeff\equiv N_{\rm eff}-3.044$, from current CMB(+BAO+BBN) measurements and forecasted sensitivities of upcoming CMB experiments. For current experiments, the quoted values are posterior means with 1$\sigma$ (68\% CL) uncertainties obtained from real data. For future experiments, the values quoted are forecasted 1$\sigma$ sensitivities or projected 95\% CL exclusion reaches, obtained from Fisher-matrix or MCMC forecasts assuming a fiducial cosmology $\DNeff=0$ (i.e., the Standard Model). These are not measurements and carry no central value of their own, they indicate how precisely a future dataset could constrain deviations from the fiducial point. Furthermore, as mentioned in Ref.~\cite{Ben-Dayan:2019gll}, a hypothetical cosmic-variance-limited (CVL) CMB polarization experiment could presumably be reduced to as low as $\DNeff \lesssim 3 \times 10^{-6}$. For our analysis, we will consider the present Planck and future CMB-HD bounds.
\begin{figure}[htb!]
\centering
\includegraphics[scale=0.157]{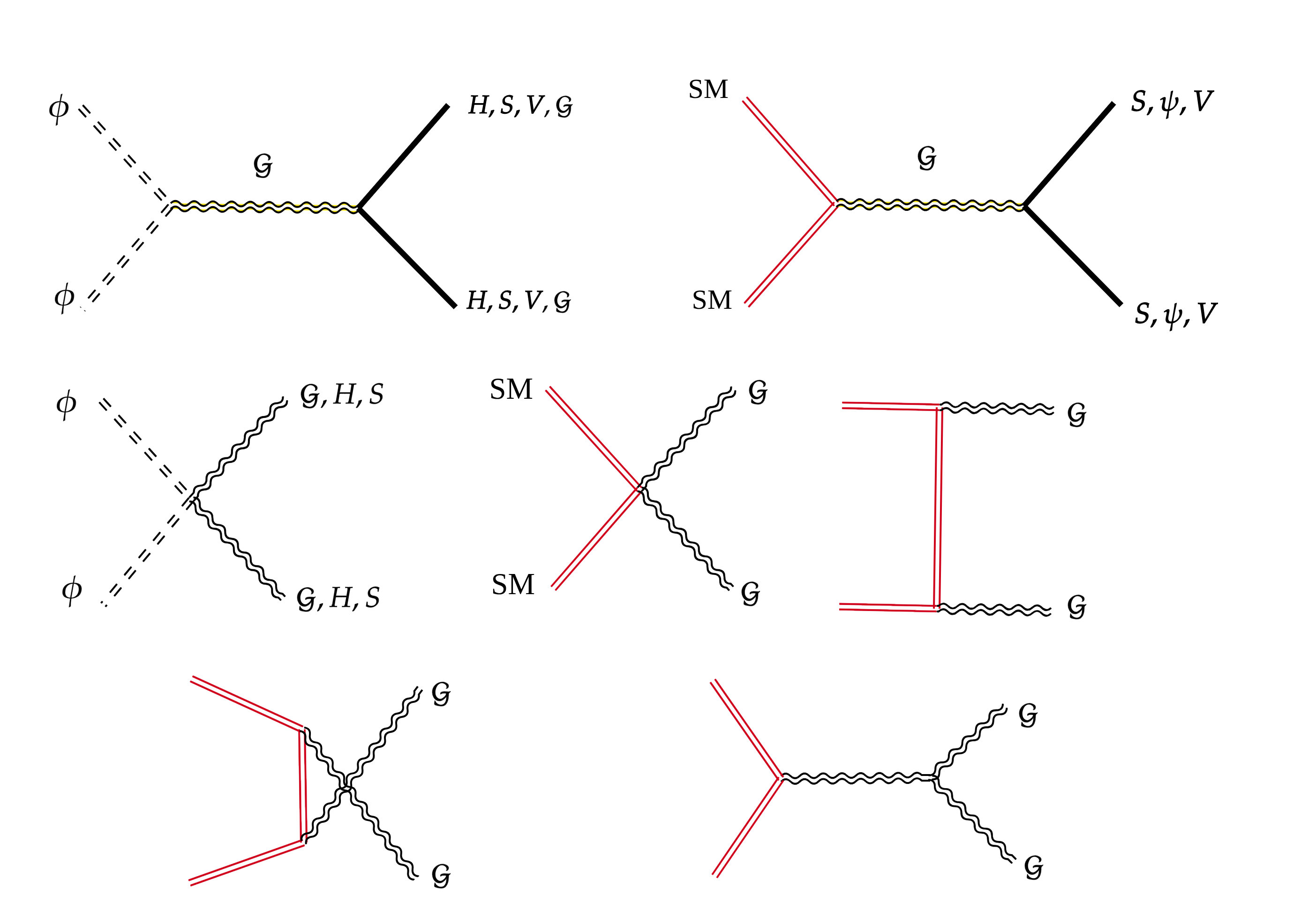}
\caption{Minimal gravitational pair-production of the SM Higgs ($H$) and DR candidates with spins-0, 1/2, 1 and 2, denoted by $S,\,\psi,\,V$ and $\mathcal{G}$, respectively. Here, $\phi$ corresponds to the inflaton condensate, and `SM' represents all the SM fields.}
\label{fig:feyn}
\end{figure}
\subsection{Minimal DR production}
\subsubsection{From thermal bath}
During reheating, DR can be produced both from scattering of the bath particles, as well as the classical inflaton condensate, considering minimal gravitational interaction due to Eq.~\eqref{Eq:lagrangian} (see top panels of Fig.~\ref{fig:feyn}). For production from the SM bath, corresponding rate is given by (see Appendices~\ref{sec:cs} and \ref{sec:thermal-rate} for details),
\begin{align}\label{eq:RXT}
\mathcal{R}_T^X=\mathcal{C}\,\frac{T^9}{M_P^4}\,,
\end{align}
where,
\begin{align}\nonumber
&\mathcal{C}\simeq
\begin{dcases}
1.65\times10^{-2}\,,
& \text{real scalar DR}\,, \\[12pt]
9.25\times10^{-2}\,,
& \text{Dirac fermion DR}\,, \\[12pt]
1.85\times10^{-1}\,,
& \text{massless vector DR}\,,
\\[12pt]
1.85\times10^{-1}\,,
& \text{spin-2 DR}\,.
\end{dcases}
\end{align}
To obtain the DR energy density $\rho_X$ at the end of reheating, we solve the following BEQ\footnote{To check whether the DRs thermalize with the SM or not, we compare the DR-SM interaction rate: $\Gamma_{\rm int}=n_{\rm DR}\,\langle\sigma v\rangle_{\text{DR}\leftrightarrow\text{SM}}$ with the Hubble rate during reheating [cf.Eq.~\eqref{eq:hubble}]. Since DRs are relativistic, hence $n_{\rm DR}\sim T^3$, with $\langle\sigma v\rangle_{\text{DR}\leftrightarrow\text{SM}}\sim T^2/M_P^4$. Together, 
\[
T<\Trh\,\left[\frac{\sqrt{10}\,\pi}{3}\,\left(M_P/\Trh\right)^3\right]^\frac{4k+8}{17k+40}\,,
\]
provides a conservative upper bound on the bath temperature such that DR is non-thermal.
}
\begin{align}\label{eq:beq-DR}
& \dot{\rho}_X+4\,H\,\rho_X=\mathcal{R}_i^X\,,
\end{align}
along with Eq.~\eqref{eq:BErhop} and \eqref{eq:BErhoR}, where $R_i^X$ corresponds to DR production rate from the thermal bath $(i\equiv T)$ as well as from the inflaton $(i\equiv\phi)$ scattering. To understand the physical interpretation of our results, we first obtain an approximate analytical solution to Eq.~\eqref{eq:beq-DR}, considering each production rate separately. We emphasize, however, that in the numerical analysis, all possible DR production rates are included simultaneously.

Considering thermal production rate of DR with the rate in Eq.~\eqref{eq:RXT},  Eq.~\eqref{eq:beq-DR} admits an analytical solution,
\begin{align}\label{eq:rhoX-therm}
&\rho_X^T(\arh)=\frac{\mathcal{C}\,(\Trh^{\xi_h})^9}{\Hend\,M_P^4}\,\frac{(\aend/\arh)^{-5}}{\left[1-\left(\aend/\arh\right)^\frac{8k-14}{k+2}\right]^{9/4}}\,\int_{\aend/\arh}^{1}\,dx\,x^\frac{k+8}{k+2}\,\left[1-x^\frac{8k-14}{k+2}\right]^{9/4}\,,
\end{align}
with $x\equiv\aend/a$. Performing the integration over $x$, this expression can be further simplified to,
\begin{align}\label{eq:rhoX-therm}
&\rho_X^T(\arh)=\frac{\mathcal{C}\,(\Trh^{\xi_h})^9}{\Hend\,M_P^4}\,\frac{(\aend/\arh)^{-5}}{\left[1-\left(\aend/\arh\right)^\frac{8k-14}{k+2}\right]^{9/4}}\,\mathfrak{h}\left(k,\frac{\aend}{\arh}\right)\,,
\end{align}
where,
\begin{align}\label{eq:hyper}
\mathfrak{h}(k,r)  \;&=\; \frac{2+k}{2(k+5)}\left[_2F_1\left(-\frac94,b,c;1\right)-\, _2F_1\left(-\frac94,b,c;\left(\frac{\aend}{\arh}\right)^p\right)\,(\aend/\arh)^\frac{2k+10}{k+2}\right]\,,
\end{align}
with $p=(8k-14)/(k+2)$, $b=(k+5)/(4k-7)$, $c=(5k-2)/(4k-7)$, $\,_2 F_1(a,b,c;z)$ being the hypergeometric function, and $\aend/\arh=\left[\rho(\arh)/\rend\right]^\frac{k+2}{6k}$ [cf. Eq.~\eqref{eq:rhoPh}].
\subsubsection{From inflaton scattering}
On top of thermal production, DR can also be produced through scattering of the classical inflaton condensate. For a minimally coupled real scalar\footnote{In the massless limit, the fermionic contribution vanishes exactly.}, the production rate is given by~\cite{Mambrini:2021zpp,Clery:2021bwz},
\begin{align}\label{eq:rate-inf-min}
& \mathcal{R}_\phi^{S}=\frac{\rho_\phi^2}{16\,\pi\,M_P^4}\,\sum_{n=1}^\infty(2n\omega)\, \left|\mathcal{P}_{2n}^k\right|^2\equiv\alpha_k^S\,M_P^5\,\left(\frac{\rho_\phi}{M_P^4}\right)^\frac{5k-2}{2k}\,,
\end{align}
where each mode $n$ transfers an energy $2n\omega$ per scattering, and the coefficients $\alpha_k^S$ are listed in Tab.~\ref{tab:alpha-k-all}. The final equality follows from the relation between the angular frequency $\omega$ and the field amplitude $\phi_0$,
\begin{align}
\omega=M_P\,\left(\frac{\phi_0}{M_P}\right)^\frac{k-2}{2}\,\sqrt{\frac{\lambda\,\pi}{2}}\,\frac{k\,\Gamma\left(1/2+1/k\right)}{\Gamma\left(1/k\right)}\,.
\end{align}
Considering production only from inflaton condensate, we obtain,
\begin{align}\label{eq:rhoX-phi}
& \rho_{S}^\phi(a_{\rm rh})\simeq\frac{\alpha_k^S\,M_P^5}{H_{\rm end}}\,\left(\frac{\rend}{M_P^4}\right)^\frac{5k-2}{2k}\,\left(\frac{k+2}{8k-14}\right)\,\left(\frac{a_{\rm end}}{a_{\rm rh}}\right)^4\,\left[1-\left(\frac{a_{\rm end}}{a_{\rm rh}}\right)^{\frac{8k-14}{k+2}}\right]\,,
\end{align}
by solving Eq.~\eqref{eq:beq-DR} analytically. Comparing Eq.~\eqref{eq:rhoX-therm} and \eqref{eq:rhoX-phi} we note, $\rho_X^T/\rho_X^\phi\propto\Trh^{3}\,M_P/\rend^4\ll1$, for $k\gg4$. This implies, in presence of both channels, minimal inflaton scattering dominates over minimal thermal scattering. Finally, it is also possible to produce spin-2 DR fields from inflaton scattering, with a rate (see Appendix~\ref{sec:condensate} for details),
\begin{align}\label{eq:rate-inf-grav}
& \mathcal{R}_\phi^{\mathcal{G}}=\frac{\rho_\phi^2}{8\,\pi\,M_P^4}\,\sum_{n=1}^\infty(2n\omega)\, \left|\mathcal{P}_{2n}^k\right|^2\equiv\alpha_k^\mathcal{G}\,M_P^5\,\left(\frac{\rp}{M_P^4}\right)^\frac{5k-2}{2k}\,.
\end{align}
Corresponding DR energy density follows from Eq.~\eqref{eq:rhoX-phi}, with $\alpha_k^S$ being replaced by $\alpha_k^\mathcal{G}$.

Before moving on, let us mention an important point about the gravitational production of massless spin-1 DR candidates from inflaton scattering. Although the inflaton condensate couples universally to all fields through graviton exchange, production of massless gauge bosons vanishes at tree level. This follows from the conformal invariance of the massless vector field in four dimensions~\cite{Kaneta:2023uwi,Ema:2019yrd}. There are, however, two caveats to this. First, the result holds for massless vectors at tree level. Loop effects through the trace anomaly, and any mass for the gauge bosons, break conformal invariance and open this channel (see, e.g., Ref.~\cite{Clery:2026rse}). Second, the vanishing is a property of the homogeneous, zero-momentum condensate. For initial states with nonzero momentum (such as the thermal bath) massless gauge boson production is allowed, and that is why thermal production is possible.
\subsection{Non-minimal DR production}
We now consider the scenario, where, the DR candidate is explicitly coupled to gravity (apart from the SM Higgs). It is worth emphasizing that the scalar case is special regarding non-minimal  gravitational interactions. The operator $\xi_S S^2\,R$ has mass dimension four and is therefore renormalizable. By contrast, no  analogous renormalizable curvature coupling exists for an exactly massless  fermion or gauge boson. For a fermion $\chi$, the lowest-dimensional operator is $(\xi_\chi/\Lambda)\,R\,\overline{\chi}\,\chi$
which has mass dimension five and must be interpreted as an effective interaction suppressed by a scale of new physics $\Lambda$, that can very naturally be the Planck scale itself. For a vector field, the operator $\xi_X\,R\,X_\mu\, X^\mu$ has mass dimension four and can be introduced for a massive Proca or Stueckelberg field. However, it is not gauge invariant for an exactly massless $U(1)$ gauge boson. The leading gauge-invariant curvature interactions for a massless vector arise instead at dimension six. Consequently, at the renormalizable level, non-minimal curvature interactions can directly modify the production of scalar dark radiation. Their fermionic  and massless vector counterparts necessarily arise from higher-dimensional operators and are therefore intrinsically more model dependent. We thus consider a non-minimally coupled spin-0 field $S$ as a DR candidate.
\subsubsection{Interactions}
With the non-minimally coupled Higgs field and DR scalar $S$, the action in the Jordan frame is given by\,\footnote{We adopt the mostly-minus metric signature $(+,-,-,-)$ and the curvature convention in which $R=6(\dot H+2H^2)$ for a spatially flat FLRW spacetime.},
\begin{align}
\mathcal{S}^J=\int d^4x\,\sqrt{-g^J}\,\left[\frac{M_P^2}{2}\,\Omega^2 R^J+\mathcal{L}_\phi^J+\mathcal{L}_S^J+\mathcal{L}_{\rm SM}^J\right]\,,
\end{align}
with
\begin{align}
\Omega(h,\,S)^2\equiv1-\frac{\xi_h\,h^2}{M_P^2}-\frac{\xi_S S^2}{M_P^2}\,,
\end{align}
where $\xi_S$ is the non-minimal coupling of the DR field with gravity\,\footnote{One could, in principle, introduce a non-minimal coupling $\xi_\phi$ between the inflaton and gravity. For simplicity, however, we set $\xi_\phi=0$. Even if such a coupling is included, we require $\xi_\phi\ll1$, given the large inflaton field values considered after inflation.} and the SM Higgs field is represented in the unitary gauge as $H\equiv\left(0~~~~h/\sqrt{2}\right)^T$. In this convention, the non-minimal terms in the Jordan-frame Lagrangian are $-\xi_h\,H^\dagger H\,R^J$ and $-\xi_S\,S^2 R^J/2$, and the conformal value for a massless scalar is $\xi=1/6$. The Lagrangians for the scalar fields $\phi$ and $S$ are given by,
\begin{align}
\mathcal{L}_\phi^J&=\frac{1}{2}\,\partial_\mu\phi\,\partial^\mu\phi-V(\phi)\,, &\mathcal{L}_S^J
&=\frac{1}{2}\,\partial_\mu S\,\partial^\mu S\,,
\end{align}
while $\mathcal{L}_{\rm SM}$ contains the full SM particle spectrum. We assume that $S$ has no direct coupling to either the inflaton $\phi$ or $h$, by construction. Therefore, any interaction between $S$ and the SM sector arises solely through its non-minimal coupling to gravity. The Ricci scalar $R^J$ in the Jordan frame is related to the Ricci scalar in the Einstein frame as~\cite{Weinberg:1972kfs,Misner:1973prb},
\begin{align}
R^J=\Omega^2
\left[R-6\,\Box\ln\Omega
+6\,\left(\partial\ln\Omega\right)^2\right]\,.
\end{align}
Performing the Weyl transformation
\begin{align}
g_{\mu\nu}^E=\Omega^2\,g_{\mu\nu}^J\,,
\end{align}
we obtain the Einstein-frame action as,
\begin{align}\label{eq:action-ein}
\mathcal{S}^E=\int d^4x\,\sqrt{-g^E}\,\left[\frac{M_P^2}{2}\,R
+\frac{1}{2}\,G_{ij}\,
g^{\mu\nu}\partial_\mu\Phi_i\partial_\nu\Phi_j-\frac{V(\phi)}{\Omega^4}\right]+\mathcal{S}_{\rm SM}^E\,,
\end{align}
where $i\in\left(h,\,\phi,\,S\right)$ and
\begin{align}\label{eq:Gij}
G_{ij}=\frac{\delta_{ij}}{\Omega^2}+\frac{3\,M_P^2}{2\,\Omega^4}\,\frac{\partial\Omega^2}{\partial\Phi_i}\,\frac{\partial\Omega^2}{\partial\Phi_j}\,,
\end{align}
is the field-space metric.  On the other hand, the terms of the Einstein-frame action for the SM sector are given by,
\begin{align}\label{eq:action-ein-SM}
\mathcal{S}_{\rm SM}^E=\int d^4x\,\sqrt{-g}\,\Bigg[&-\frac14\,g^{\mu\nu}g^{\lambda\rho}\,\mathcal{V}_{\mu\lambda}^{(a)}
\mathcal{V}_{\nu\rho}^{(a)}
+\frac{1}{\Omega^2}\,
\bigg|\left(g_2\,\tau^a\,W_\mu^a
+\frac{g_1}{2}\,Y\,B_\mu\right) H\bigg|^2
\nonumber\\&
+\frac{1}{\Omega}\,\mathcal{L}_Y
-\frac{V(H)}{\Omega^4}\Bigg]\,.
\end{align}
Here, $\mathcal{V}^{(a)}$ collectively denotes the SM gauge bosons, including both the Abelian and non-Abelian gauge fields, while $f$ represents all SM fermions (quarks and leptons). The fermion fields have been redefined as $f\to\Omega^{3/2}\,f$ to obtain canonically normalized kinetic terms. Here, $W_\mu^a$ and $B_\mu$ are the $SU(2)_L$ and $U(1)_Y$ gauge bosons, respectively, with corresponding gauge coupling strengths $g_2$ and $g_1$. Here, $Y$ denotes the hypercharge and $\tau^a=\sigma^a/2$ are the Pauli matrices. The Higgs potential is given by, $V(H)=-\mu_H^2\,|H|^2+\lambda_H\,|H|^4$, and the Yukawa interactions are encoded in $\mathcal{L}_Y$. We work in the small-field limit,
\begin{align}
&\frac{|\xi_h|\,h^2}{M_P^2}\ll1\,, &
\frac{|\xi_S|\,S^2}{M_P^2}\ll1\,,
\end{align}
such that, all terms in Eq.~\eqref{eq:action-ein} can be perturbatively expanded in powers of $M_P^{-2}$. This allows us to identify the effective interactions between $S$ and the SM fields that arise purely from the non-minimal gravitational couplings. From Eq.~\eqref{eq:action-ein}, we obtain the following effective interactions involving a pair of $S$ and a pair of SM/inflaton fields (2-to-2 processes),
\begin{align}\label{eq:Lnm}
&\mathcal{L}_{\rm int}\supset\underbrace{\frac{\xi_h}{2\,M_P^2}\,h^2\,\left(\partial_\mu S\right)\,\left(\partial^\mu S\right)+\frac{\xi_S}{2\,M_P^2}\,S^2\,\left(\partial_\mu h\right)\,\left(\partial^\mu h\right)+\frac{6\,\xi_h\,\xi_S}{M_P^2}\,h\,S\,\left(\partial_\mu h\right)\,\left(\partial^\mu S\right)}_{\text{thermal scattering}}   \nonumber\\&
\underbrace{+\frac{\xi_S}{2\,M_P^2}\,S^2\,\left(\partial_\mu\phi\right)\,\left(\partial^\mu\phi\right)-\frac{2\,\xi_S}{M_P^2}\,V(\phi)\,S^2}_{\text{ inflaton scattering}}\,.
\end{align}
above the temperature of electroweak symmetry breaking. This is the interaction Lagrangian of our interest, as bulk of the DR is produced at high reheating temperatures.
\subsubsection{Production rates}
Besides the minimal radiation production, the non-minimal coupling of Higgs bosons to gravity provides an additional channel to reheat. Even though there is no explicit coupling between the Higgs and the inflaton, the Higgs-gravity non-minimal coupling gives rise to an effective interaction in the Einstein frame as,
\begin{align}\nonumber
&\mathcal{L}_{h\phi}=-\frac{2\,\xih}{M_P^2}\,h^2\,V(\phi)+\frac{\xih}{2\,M_P^2}\,h^2\,\left(\partial_\mu\phi\right)^2\,.
\end{align}
The total rate involving both minimal and non-minimal contributions is then given by~\cite{Clery:2022wib,Co:2022bgh},
\begin{equation}
(1+w_\phi)\,\Gamma_\phi\, \rho_\phi=(\alpha_k^{\xi_h})\,M_P^5\,\left(\frac{\rho_{\phi}}{M_P^4}\right)^{\frac{5k-2}{2k}}\equiv \mathcal{R}_{\phi\to R}\,.
\label{ratexi}
\end{equation}
The numerical estimates of the coefficient $\alpha_k^{\xi_h}$ for different values of $k$ are provided in Tab.~\ref{tab:alpha-k-all}, where substituting $\xi_h=0$ one gets back the minimal case. In presence of the  non-minimal coupling, the reheating temperature becomes,
\begin{align}\label{eq:non-minimal-trh}
& \left(\Trh^{\xi_h}\right)^4\simeq\frac{30}{\pi^2\,\gs(\Trh^{\xih})}\, M_P^4\,\left(\frac{\rend}{M_P^4}\right)^{\frac{4k-7}{k-4}}\,\left(\frac{(\alpha_k^{\xi_h})\,\sqrt{3}\,(k+2)}{8k-14}\right)^\frac{3k}{k-4}\,,
\end{align}
while the maximum temperature reads,
\begin{align}\label{eq:tmax-xi}
& \left(\Tmax^{\xi_h}\right)^4\simeq\frac{5\sqrt{3}}{\pi^2\,\gs(\Tmax^{\xih})}\,
(\alpha_k^{\xi_h})\,M_P^4\,\left(\frac{\rho_{\rm end}}{M_P^4}\right)^{\frac{2k-1}{k}}\,\left(\frac{k+2}{2k-1}\right)\,\left(\frac{2k+4}{6k-3}\right)^{\frac{2k+4}{4k-7}}\,.
\end{align}
With non-minimal contribution taken into account, we note that reheating can be completed before the onset of BBN for $k>4$ by properly adjusting $\xi_h$.

In the high temperature regime ($T\gg T_{\rm EW}$), the non-minimally coupled DR is produced from the thermal bath with a total $hh\to SS$ cross-section,
\begin{align}
& \sigma(s)_{hh\to SS}^{\rm tot}=\frac{s}{1920\,\pi\, M_P^4}\,[2+f(\xi_h,\,\xi_S)]\,,
\end{align}
obtained by taking into account the interference between the minimal and non-minimal DR production from the thermal bath\footnote{This contribution has been overlooked in Ref.~\cite{Ghoshal:2026zak}.}, with
\begin{align}\label{eq:f}
f({\xi_h,\xi_S})=\frac{5}{3}\,\left[(1-6\,\xi_h)^2\,(1-6\,\xi_S)^2-1\right]\,.
\end{align}
The analytical cross-sections are computed using  \texttt{FeynRules}~\cite{Alloul:2013bka}, \texttt{CalcHEP}~\cite{Belyaev:2012qa} and \texttt{FeynCalc}~\cite{Mertig:1990an,Shtabovenko:2016sxi,Shtabovenko:2020gxe,Shtabovenko:2024feyncalc10}. It is worth noting that in the limit $\xi_h,\,\xi_S\to0$, the above expression reduces to
\begin{align}
& \sigma(s)_{hh\to SS}\Big|_{\xi_h,\xi_S=0}=\frac{s}{960\pi\,M_P^4}\,,
\end{align}
which corresponds to the minimal $S$-production, as reported in Appendix~\ref{sec:cs}. This verifies the fact that in the absence of explicit non-minimal coupling, DR can still be produced minimally from the thermal bath. Total thermal production rate, including the minimal fermion and gauge-boson channels, is then given by
\begin{align}\label{eq:RT-tot}
&\mathcal{R}_T^{\text{tot}}=\frac{T^9}{20\,\pi^5\,M_P^4}\,\left[101+4\,f({\xi_h,\xi_S})\right]\,.
\end{align}
Thus, spin-0 DR energy density at the end of reheating due to minimal and non-minimal contributions taken together becomes,
\begin{align}\label{eq:rhoX-tot}
&\rho_T^{\text{tot}}(\arh)=\frac{(\Trh^{\xi_h})^9\,[101+4\,f({\xi_h,\xi_S})]}{(20\,\pi^5)\,\Hend\,M_P^4}\,\frac{(\aend/\arh)^{-5}}{\left[1-\left(\aend/\arh\right)^\frac{8k-14}{k+2}\right]^{9/4}}\,\mathfrak{h}\left(k,\frac{\aend}{\arh}\right)\,,
\end{align}
where $\mathfrak{h}[...]$ is defined in Eq.~\eqref{eq:hyper}. Note that, the energy density shows characteristic $\Trh^9$-dependence.
\begin{table}[htb!]
\centering
\renewcommand{\arraystretch}{1.5}
\begin{tabular}{c|cc}
\toprule
DR spin & Thermal bath $(\mathcal{R}_T^X)$ & Inflaton condensate $(\mathcal{R}_\phi^X)$ \\
\midrule
$0$ (minimal)     & $1.65\times10^{-2}\,\left(T^9/M_P^4\right)$ & $\alpha_k^S$ [Eq.~\eqref{eq:rate-inf-min}] \\
$0$ (non-minimal) & $1.63\times10^{-4}\,\left(T^9/M_P^4\right)\,\left[101+4\,f(\xi_h,\xi_S)\right]$ & $\alpha_k^{\xi_S}$ [Eq.~\eqref{eq:rate-inf-xis}]\\
$1/2$             & $9.25\times10^{-2}\,\left(T^9/M_P^4\right)$ & $0$ \\
$1$               & $1.85\times10^{-1}\,\left(T^9/M_P^4\right)$ & $0$ (tree level) \\
$2$               & $1.85\times10^{-1}\,\left(T^9/M_P^4\right)$ & $\alpha_k^{\mathcal{G}}$ [Eq.~\eqref{eq:rate-inf-grav}]\\
\bottomrule
\end{tabular}
\caption{Summary of gravitational DR production rates from the SM thermal bath and from inflaton condensate scattering considered in this work. For the inflaton channel, the entries denote the coefficient $\alpha_k^i$ in $\mathcal{R}_\phi^X=\alpha_k^i\,M_P^5\,(\rho_\phi/M_P^4)^{\frac{5k-2}{2k}}$, with values listed in Tab.~\ref{tab:alpha-k-all}. The function $f(\xi_h,\xi_S)$ is given by  Eq.~\eqref{eq:f}.}
\label{tab:rates}
\end{table}

Taking into account both the minimal graviton-mediated contribution and the contribution induced by the non-minimal coupling, the total spin-0 DR production rate from the scattering of the inflaton condensate is\footnote{In the non-minimal scenario, DR does not thermalize with the SM bath provided
\[
|\xi_h\xi_S|\lesssim
\frac{\pi^2}{\sqrt{108}}
\left(\frac{\gs(T_{\rm rh})}{90}\right)^{1/4}
\left(\frac{M_P}{T_{\max}}\right)^{3/2}
\left(\frac{T_{\max}}{T_{\rm rh}}\right)^{\frac{k-4}{2(k+2)}}\,.
\]
This condition provides a conservative estimate of the thermalization bound. },
\begin{align}\label{eq:rate-inf-xis}
\mathcal{R}_\phi^{\xi_S}
&=\frac{\rho_\phi^2}{16\,\pi\,M_P^4}\,\left(1-6\,\xi_S\right)^2\,\sum_{n=1}^\infty(2n\omega)\,\left|\mathcal{P}_{2n}^k\right|^2\equiv\,\alpha_k^{\xi_S}\,M_P^5\,\left(\frac{\rp}{M_P^4}\right)^\frac{5k-2}{2k}\,,
\end{align}
where numerical values of $(\alpha_k^{\xi_S})$ are given in Tab.~\ref{tab:alpha-k-all}. Plugging Eq.~\eqref{eq:rate-inf-xis} in Eq.~\eqref{eq:beq-DR}, we obtain,
\begin{align}\label{eq:rhoX-phi-xis}
& \rho_\phi^{\xi_S}(a_{\rm rh})\simeq\frac{(\alpha_k^{\xi_S})\,M_P^5}{H_{\rm end}}\,\left(\frac{\rend}{M_P^4}\right)^\frac{5k-2}{2k}\,\left(\frac{k+2}{8k-14}\right)\,\left(\frac{a_{\rm end}}{a_{\rm rh}}\right)^4\,\left[1-\left(\frac{a_{\rm end}}{a_{\rm rh}}\right)^{\frac{8k-14}{k+2}}\right]\,.
\end{align}
In Tab.~\ref{tab:rates} we provide a summary of the production rate of all the DR fields considered in this work.
\begin{figure}[t!]
\centering
\includegraphics[width=0.5\textwidth]{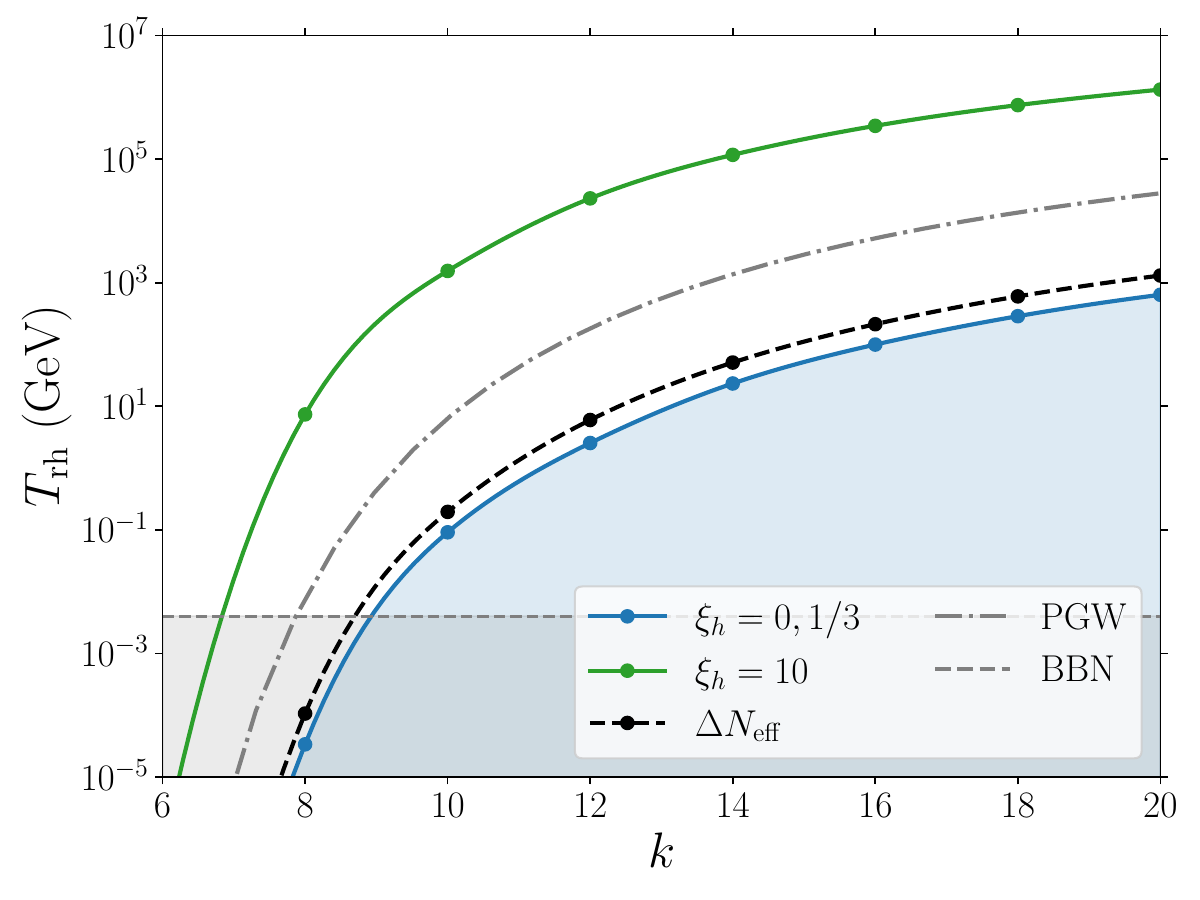}\includegraphics[width=0.5\textwidth]{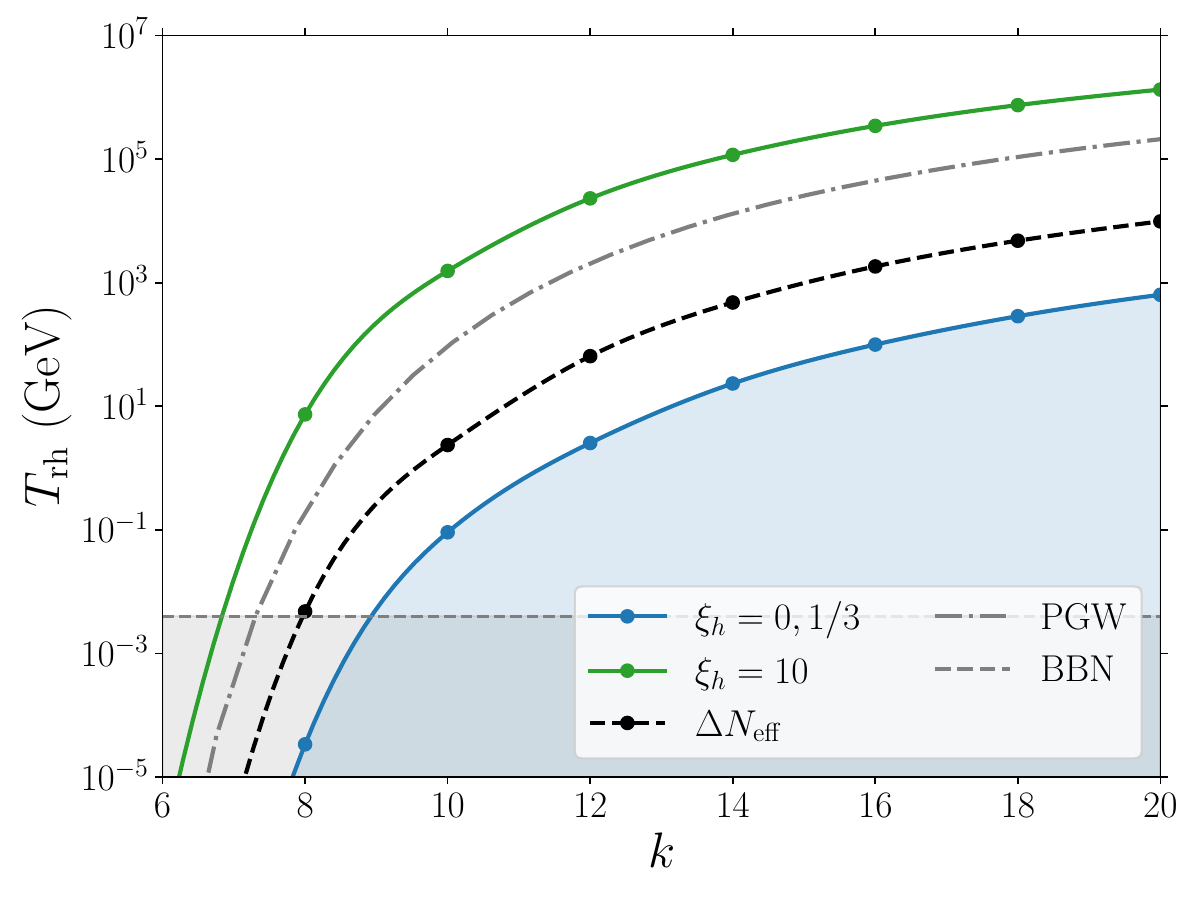}\\[10pt]
\includegraphics[width=0.5\textwidth]{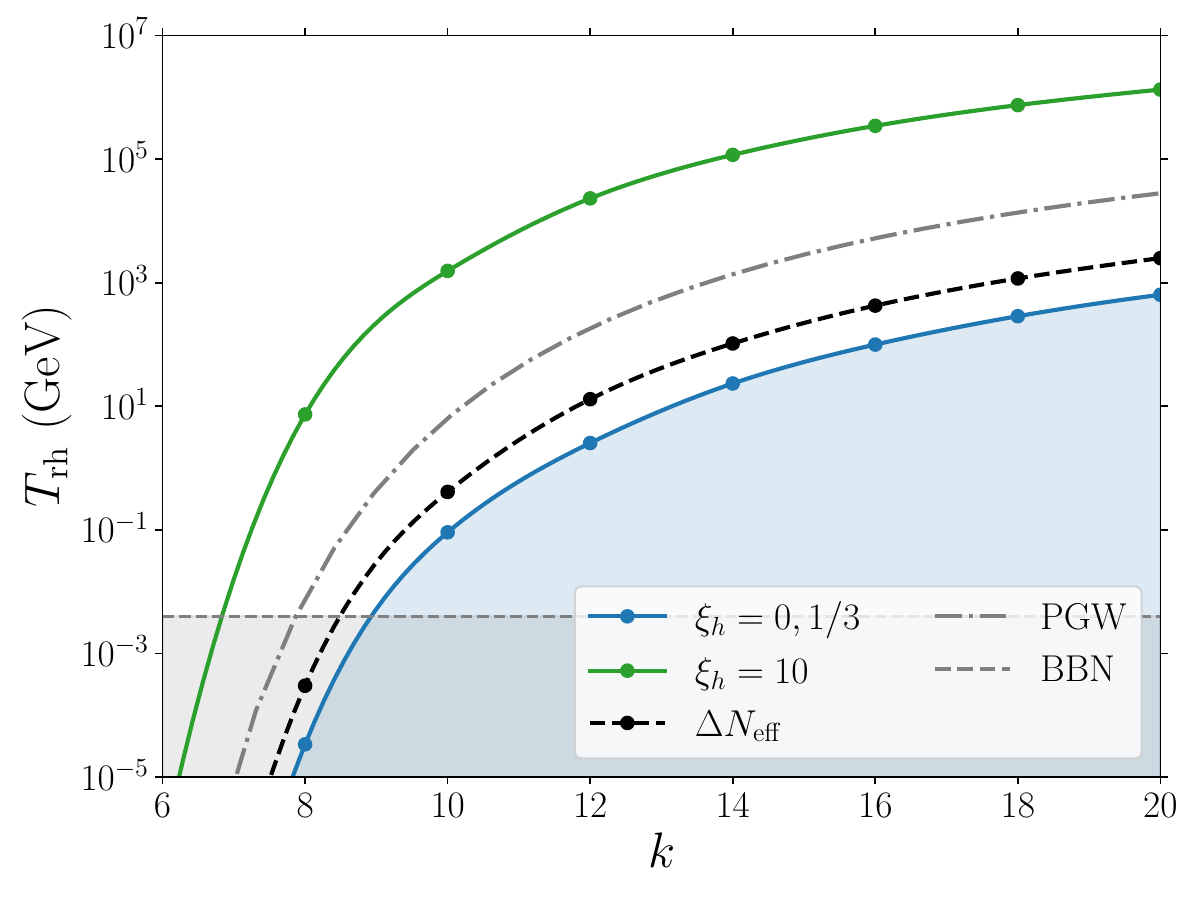}\includegraphics[width=0.5\textwidth]{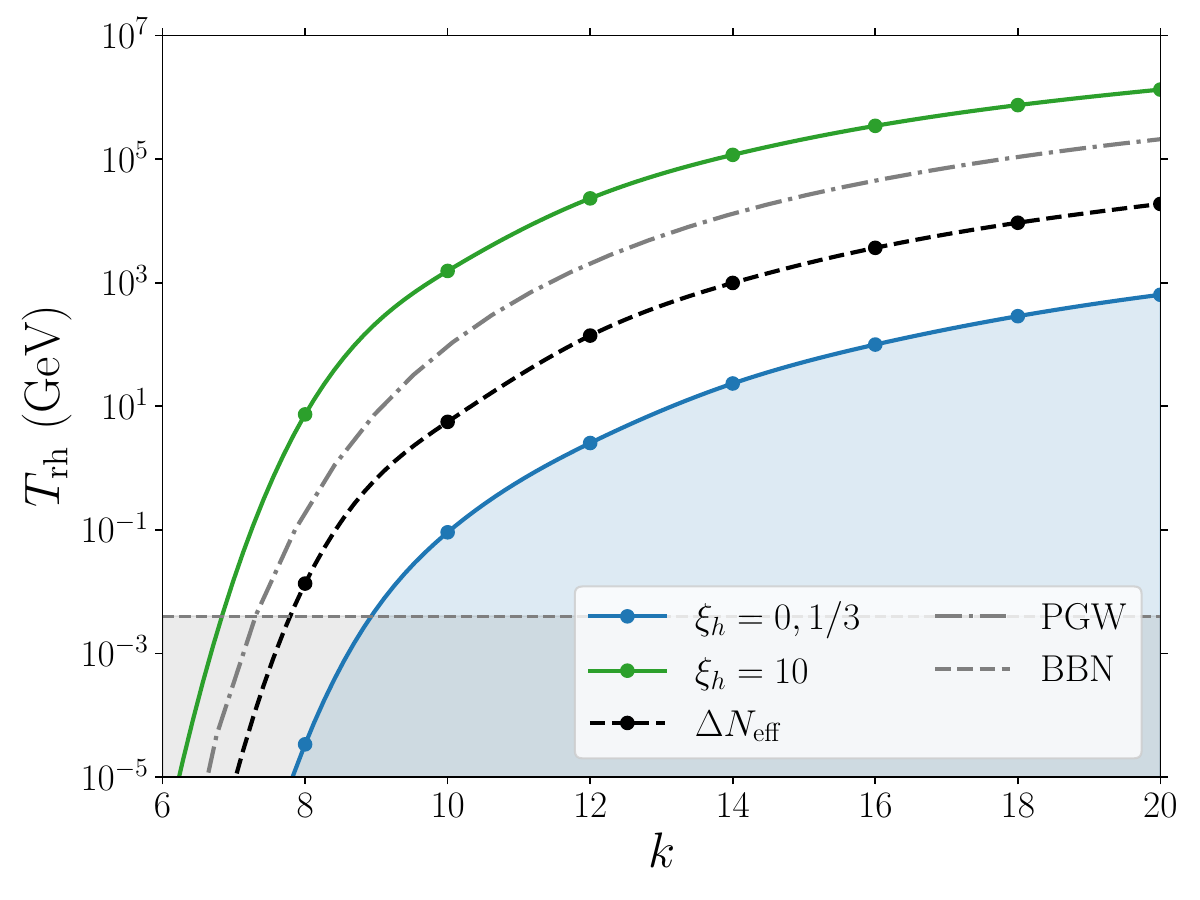}
\caption{Minimal gravitational DR production. We show $\DNeff$ contours corresponding to Planck (left panel) and CMB-HD (right panel), for spin-0 (top panel) and spin-2 (bottom panel). The green solid contour corresponds to $\xih=10$, as a representative, showing $\Trh$ in contrast with that for $\xih=0$. The dot-dashed gray contour corresponds to bound on inflationary PGW production. The blue shaded region below $\xih=0$ corresponds to $0\leq\xih\leq1/3$, while the gray shaded region below $\Trh=4$ MeV (dashed horizontal line) is forbidden from BBN (see text for details).}
\label{fig:minimal}
\end{figure}
\begin{figure}[htb!]
\centering
\includegraphics[width=0.75\textwidth]{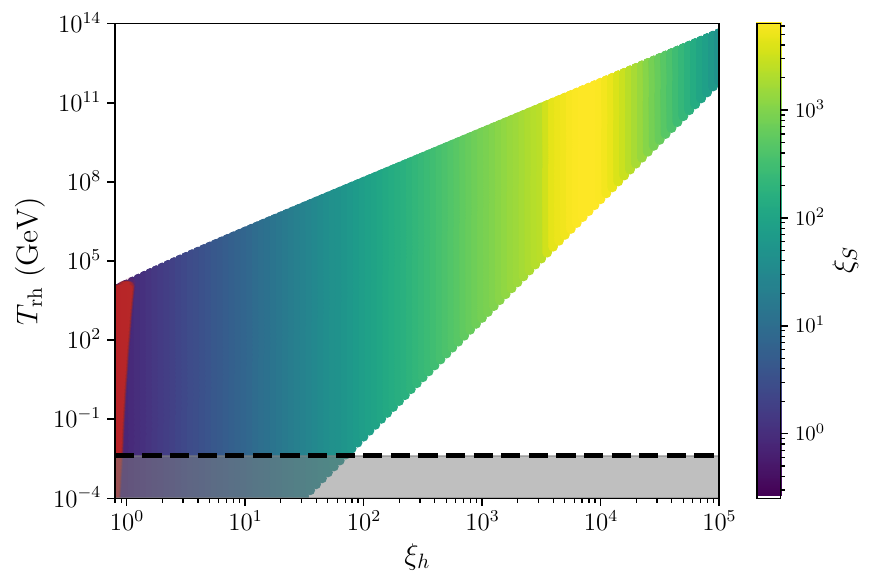}\\[10pt]
\includegraphics[width=0.75\textwidth]{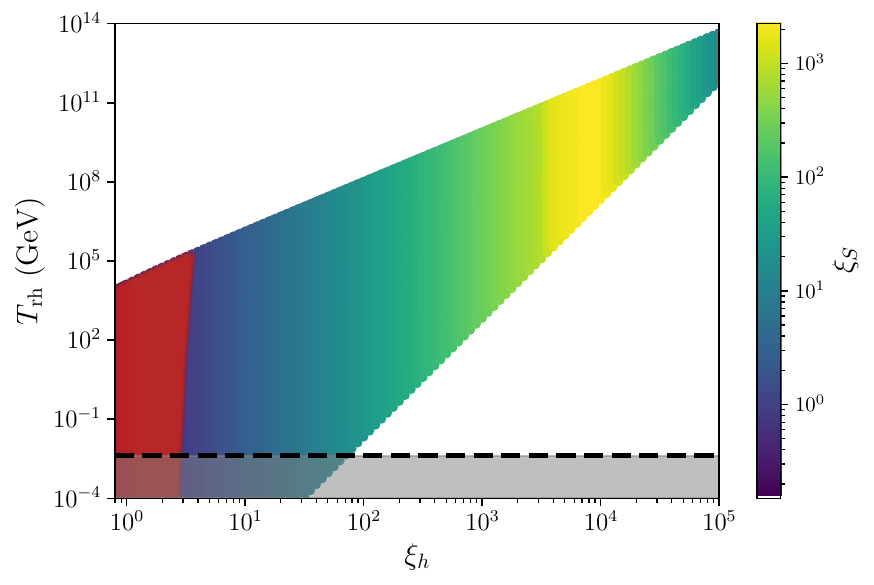}
\caption{Non-minimal scalar DR production. The coloured region satisfies the present Planck (top panel) and projected CMB-HD (bottom panel) bound on $\DNeff$. The colour scale indicates the value of $\xi_S$ that saturates the adopted upper bound from corresponding experiment on $\DNeff$. The gray shaded region is excluded by the BBN bound on $\Trh$. The red shaded region is disallowed due to inflationary PGW overproduction (see text for details).}
\label{fig:heatmap}
\end{figure}
\subsection{Gravitational waves as dark radiation}
\label{sec:neff-pgw}
During inflation, quantum fluctuations naturally generate a nearly scale-invariant spectrum of tensor metric perturbations on super-Hubble scales. In the standard post-inflationary cosmological history, these tensor modes re-enter the Hubble horizon during radiation domination, preserving the scale-invariant form of the inflationary primordial gravitational wave (PGW) spectrum. However, this picture changes in non-standard cosmological histories. In particular, the presence of an early stiff phase with $w_\phi>1/3$ modifies the evolution of GW modes that re-enter the horizon during this epoch, resulting in a blue-tilted GW spectrum~\cite{Giovannini:1998bp,Giovannini:1999bh,Riazuelo:2000fc,Seto:2003kc,Boyle:2007zx,Stewart:2007fu,Li:2021htg,Artymowski:2017pua,Caprini:2018mtu,Bettoni:2018pbl,Figueroa:2019paj,Opferkuch:2019zbd,Bernal:2020ywq,Ghoshal:2022ruy,Caldwell:2022qsj,Gouttenoire:2021jhk,Haque:2021dha,Chakraborty:2023ocr,Barman:2023ktz,Barman:2024slw,Maity:2024cpq}. As discussed in Refs.~\cite{Figueroa:2019paj,Ghoshal:2023phi,Barman:2023ktz,Chakraborty:2023ocr}, leading to excessive GW energy density around the time of BBN. This can potentially violate the $\DNeff$ constraint. Typically, in the minimal gravitational reheating scenario, obtaining a reheating temperature above the BBN scale requires $w_\phi\gtrsim0.65$. Such a large EoS parameter, as we will show below, is incompatible with the $\DNeff$ bound because of the resulting overproduction of GWs. Details of the inflationary PGW spectrum are provided in Appendix~\ref{sec:pgw}. Since the energy density of gravitational waves  redshifts in the same way as that of free radiation, inflationary PGWs can be treated as an additional radiation component and constrained through measurements of $\DNeff$. In terms of the present day GW spectrum, the constraint can be written as~\cite{Maggiore:1999vm,Boyle:2007zx,Caprini:2018mtu},
\begin{align}\label{eq:GW-neff} & \left(\frac{h^2 \rho_\text{GW}}{\rho_c}\right)\Bigg|_0= \int_{f_\text{BBN}}^{\fmax}\,\frac{df}{f}\,h^2\,\ogw^{(0)}(f) \leq\frac{7}{8}\,\left(\frac{4}{11}\right)^\frac{4}{3}\,\Omega_\gamma^{(0)}\,h^2\DNeff\,,
\end{align}
which leads to,
\begin{align}\label{eq:GW-neff2}
\ogw^{(0)}\,h^2\leq 5.62\times 10^{-6}\,\DNeff\,,
\end{align}
where, $\Omega_\gamma^{(0)}\,h^2\simeq 2.47\times 10^{-5}$ is the relic photon abundance at the present epoch while $f=\mathbb{K}/(2\pi a_0)$ is the present day frequency of the physical wave number $\mathbb{K}$. The upper limit of the integral, $\fmax$, corresponds to the mode that re-enters the horizon immediately after the end of inflation, with
$\mathbb{K}_{\rm max}=a_{\rm end}H_{\rm end}$, and therefore given by $\fmax=\left(\aend\,\Hend\right)/\left(2\pi\,a_0\right)$. The lower limit, $f_{\rm BBN}\simeq2\times10^{-11}\,\mathrm{Hz}$, corresponds to the mode satisfying
$\mathbb{K}_{\rm BBN}=a_{\rm BBN}H_{\rm BBN}$ at the time of BBN. The inflationary PGW energy density relative to the radiation bath can be expressed as,
$\rho_{\rm GW}/\rho_R\propto\left(M_P^2\,H_{\rm hc}^2/8\,\rho_R\right)$~\cite{Boyle:2005se,Barman:2022qgt}, with ``hc'' denoting horizon crossing. Thus, for the modes re-entering during radiation domination, the resulting GW spectrum is approximately scale invariant. In contrast, modes that re-enter during the inflaton-dominated era experience an enhancement proportional to $\rho_\phi/\rho_R|_{\rm hc}\propto\left(\arh/a_{\rm hc}\right)^\frac{2k-8}{k+2}$ [cf.Eq.~\eqref{eq:rhoPh}] evaluated at horizon crossing (see Appendix~\ref{sec:pgw} for details). The largest enhancement therefore occurs for the mode that re-enters the horizon immediately after inflation. For minimal gravitational reheating, this enhancement is found to be $\rend/\rR(\Tmax)\simeq\left[5.2\times10^{13}-6.2\times10^{13}\right]$, for $k\in[8,20]$, leading to $\Omega_{\rm GW}h^2\simeq\left[2.6\times 10^{-3}-3.1\times 10^{-3}\right]$. This prediction is in clear tension with the current constraint from Planck on $\DNeff$ [cf. Eq.~\eqref{eq:GW-neff2}]. A possible way to resolve this tension is to increase the radiation energy density relative to the GW energy density by introducing an additional, non-minimal source of radiation. This can be understood from the fact that the radiation energy density can be increased with an enhanced non-minimal coupling, compared to the minimal production. Consequently this relaxes $\DNeff\propto \rGW/\rR$, by diluting excess GW energy density produced during reheating. This is the primary motivation of introducing non-minimal coupling in the present analysis.

The spin-2 gravitons produced through thermal scattering in the primordial plasma, on the other hand, contribute to the {\it thermal} PGW background. The spectrum of thermal PGWs has been extensively studied in the literature, for example, in Refs.~\cite{Ghiglieri:2015nfa,Ghiglieri:2020mhm,Ringwald:2020ist,Ghiglieri:2022rfp,Ghiglieri:2024ghm}, mainly assuming a standard radiation dominated universe, while  Ref.~\cite{Bernal:2024jim} considered post-inflation reheating. Note that, here we are considering graviton pair productions only. Corresponding energy density of such thermally produced gravitons during reheating is given by Eq.~\eqref{eq:rhoX-therm}.
\section{Results and discussions}
\label{sec:result}
Following the discussions in the previous sections, in order to track $\rho_X$ during reheating, we numerically solve the following set of coupled BEQs,
\begin{align}
    &\frac{d\rho_\phi}{dt} + 3H\,(1+w_\phi)\, \rho_\phi = -\mathcal{R}_{\phi\to R}-\mathcal{R}_\phi^{X}\,,\nonumber\\
    &\frac{d\rho_R}{dt} + 4H\, \rho_R=\mathcal{R}_{\phi\to R}-\mathcal{R}_T^X\,,\nonumber\\
    &\frac{d\rho_X}{dt} + 4H\,\rho_X = \mathcal{R}_T^X+\mathcal{R}_\phi^{X}\,,
    \nonumber\\
    & H=\sqrt{\frac{\rp+\rR+\rho_X}{3\,M_P^2}}\,,
\end{align}
where, $\mathcal{R}_T^X$ is given by
Eq.~\eqref{eq:RXT} for $X=\psi,\,V,\,\mathcal{G}$, while for $S$, because of its non-minimal coupling, $\mathcal{R}_T^S\equiv \mathcal{R}_T^{\rm tot}$ [cf. Eq.~\eqref{eq:RT-tot}], and $\mathcal{R}_\phi^{\mathcal{S,G}}$ are provided in Eq.~\eqref{eq:rate-inf-xis} ($\mathcal{R}_\phi^{\xi_S}$) and Eq.~\eqref{eq:rate-inf-grav} ($\mathcal{R}_\phi^{\mathcal{G}}$). We consider $\{k,\,\xi_h,\,\xi_S\}$ to be the set of independent parameters for numerical analysis.

We begin with the {\it minimal} scenario, in which DR fields are produced through minimal graviton-mediated scattering of the thermal bath, as well as the inflaton condensate. We however consider that the radiation receives contribution through the Higgs non-minimal coupling. This is a phenomenologically interesting scenario as it will provide some insight about the compatibility of minimal DR production with gravitational reheating. Corresponding results are shown in Fig.~\ref{fig:minimal}. For minimal DR production the only free parameter is $k$, which decides $\Trh$ [cf. Eq.~\eqref{eq:grav-trh}]. However, once a non-minimal coupling $\xih$ is introduced, $\Trh$ can be varied by tuning $\xih$, as shown by the representative green solid curve, corresponding to $\xih=10$. For a given $k$, as one can see following the black dashed curves, the minimal gravitational reheating leads to an overproduction of dark radiation relative to the observational upper bound on
$\Delta N_{\rm eff}$. Also, CMB-HD (right panel) provides tighter constraint on $\Trh$ (and therefore on $\xih$), compared to Planck (left panel) because of improved sensitivity. The light-blue shaded region can be obtained by scanning over $0\leq\xih\leq1/3$, where $\xih=1/3$ is identical with the $\xi_h=0$ contour due the conformal nature $(1-6\,\xih)$ of the $\phi\phi\to hh$ interaction rate. Finally, overproduction of inflationary PGW due to stiff background during reheating rules out $\xih\lesssim 1.42$ due to Planck bound on $\DNeff$, and $\xih\lesssim 3.84$ due to CMB-HD, for $k\sim16$. As it is evident, minimal gravitational reheating is completely ruled out from $\DNeff$ bound either in the form of extra massless (spin-0/spin-2) species, or from the inflationary PGW overproduction.

The parameter space for the {\it non-minimally coupled} $(\xis\neq0)$ scenario is shown in Fig.~\ref{fig:heatmap}, considering the present constraint on $\DNeff$ due to Planck in the top panel. Here we have scanned over $k\in[6,\,20]$. For a fixed $\xih$, lowering $k$, lowers $\Trh^{\xi_h}$ following Eq.~\eqref{eq:non-minimal-trh}. For instance, with $\xi_h=100$, we find $\Trh\simeq\{2.2\times10^{-2},\,1.0\times10^8\}$, corresponding to $k=\{6,\,20\}$. Consequently, we see two boundaries corresponding to $k=6$ (lower) and $k=20$ (upper), for any choice of $\xih$. To understand the variation of $\xi_S$ along the colourbar, we first note that for lower $\Trh$ (lower $\xi_h$), the non-thermal contribution dominates while as $\Trh$ starts increasing (because of larger $\xi_h$), the thermal contribution begins to become important until a point where $\rho_T^{\rm tot}(\arh)\simeq\rp^{\xi_S}(\arh)$ is reached. This equality, following Eqs.~\eqref{eq:rhoX-tot} and \eqref{eq:rhoX-phi-xis}, leads to an approximate relation,
\begin{align}
\xi_h\,\xi_S\approx\left[
\frac{\pi^5\alpha_k^{\xi_S}}{3456\,\mathfrak h(k,0)}\,\left(\frac{\pi^2g_\star(T_{\rm rh})}{30}\right)^{3/2}
\right]^{1/2}\,\left(\frac{\rho_{\rm end}}{M_P^4}\right)^{1/2}
\left(\frac{M_P}{T_{\rm rh}^{\xi_h}}\right)^{3/2}\,,
\end{align}
in the limit $\xi_{h,S}\gg 1$, $k\gg 4$, and $a_{\rm end}\ll a_{\rm rh}$, where $\mathfrak h_(k,0)\simeq 0.348$. Since $\alpha_k^{\xi_S}\simeq36\,\alpha_k^S\,\xi_S^2$ in this limit, the transition between the two production regimes is approximately independent of $\xi_S$. As is evident, raising $\xi_h$ further enhances the thermal contribution relative to the non-thermal one. In the thermal-dominated regime, combining Eqs.~\eqref{eq:non-minimal-trh} and~\eqref{eq:rhoX-tot}, we find $\Delta N_{\rm eff}\propto\xi_h^{9/2}\xi_S^2$ for fixed $k$ and approximately constant relativistic degrees of freedom. Therefore, $\xi_S$ must be lowered to obtain a constant $\Delta N_{\rm eff}$, as $\xi_h$ is increased. Conversely, in the condensate-dominated regime, $\Delta N_{\rm eff}\propto \alpha_k^{\xi_S}/\alpha_k^{\xi_h}$, and hence a larger $\xi_h$ must be compensated by a larger $\xi_S$. Note that, the red shaded region is ruled out from inflationary PGW overproduction, that we already have seen in the top panel of Fig.~\ref{fig:minimal}. This bound gets more stringent for CMB-HD, as one can see from the bottom panel.

For completeness, let us mention the theoretical and experimental bounds on the Higgs non-minimal coupling. In~\cite{Atkins:2012yn,Xianyu:2013rya,Wu:2019hso} it was shown that $|\xi_h|\gtrsim \mathcal{O}(10^{15})$ is excluded from LHC Higgs data. The lower bound on $\xi_h$ arises from vacuum instability of the SM during inflation. As it has been shown in~\cite{Mantziris:2020rzh} (see also Refs.~\cite{Markkanen:2018pdo,Markkanen:2018bfx,PhysRevD.98.023532} for related discussions), the bound for the Higgs non-minimal coupling at the electroweak (EW) scale is $\xi_h^{\rm EW}\gtrsim 0.06$ from vacuum stability, for the central value of the top quark mass, valid for quadratic, quartic and Starobinsky-like inflationary models. We would also like to comment on the viability of the perturbative approach adopted here. For $k>4$, the inflaton energy density redshifts faster than radiation, causing the equation of state to evolve from a stiff phase ($w>1/3$) to radiation domination ($w=1/3$). In this regime, the coherent inflaton condensate fragments into relativistic quanta with energy density scaling as $a^{-4}$~\cite{Lozanov:2016hid,Lozanov:2017hjm}. This fragmentation, driven by inflaton self-interactions, involves non-perturbative effects such as parametric and tachyonic resonance~\cite{Kofman:1997yn,Dufaux:2006ee} and typically requires lattice simulations for a complete treatment (see, e.g.,~\cite{Greene:1997fu,Green:1999yh,Amin:2011hj,Lozanov:2016hid,Figueroa:2016wxr,Lozanov:2017hjm,Garcia:2023eol,Garcia:2023dyf,Barman:2025lvk}), which is beyond the scope of the present work.
\section{Conclusions}
\label{sec:conc}
At the end of inflation, the Universe is generally cold and nearly empty of particles, with its energy density dominated by the approximately homogeneous inflaton field. To establish the hot Big Bang picture from this, the energy stored in the inflaton must be transferred to other particle species, eventually populating the relevant degrees of freedom of the Standard Model (SM). This process, known as reheating, leads to a hot, thermal, radiation dominated Universe and sets the initial conditions for Big Bang nucleosynthesis. Besides producing the ordinary matter that makes up our Universe, reheating can also generate exotic cosmic relics, such as dark radiation (DR), that are relativistic species beyond the SM.

Since gravity couples universally to energy and momentum, it provides a natural portal for producing both visible and dark sectors during reheating. In this work, we investigate the gravitational production of these two sectors, considering both minimal and non-minimal couplings to gravity. In the minimal scenario, we find that DR production is dominated by scattering of the inflaton condensate rather than by scattering within the thermal bath. However, the resulting overproduction of spin-0 and spin-2 DR rules out minimal gravitational reheating. In contrast, both inflaton condensate and thermal bath scattering contribute in the non-minimally coupled scenario. Furthermore, non-minimal couplings relax the constraints on the inflationary gravitational wave background imposed by DR. Using the bounds on the DR abundance, parametrized by $\DNeff$ from cosmic microwave background observations, we find that it is possible to constrain a range of reheating temperature from few MeV's to several orders of GeV's, depending on the shape of the inflaton potential during reheating. These constraints can, in turn, be translated into bounds on the non-minimal Higgs-gravity coupling, providing complementary probes to those from collider experiments and vacuum stability considerations.
\section*{Acknowledgments}
BB would like to acknowledge SRM University-AP for support through the Internal Research Grant Policy. BB also acknowledges the use of {\tt Package-X}~\cite{Patel:2016fam} for performing computations of decay and scattering amplitudes, and Abhik Sarkar, Simon Cléry for useful discussions. KL would like to acknowledge the support from the Department of Atomic Energy (DAE), Government of India. OZ has been partially supported by Sostenibilidad-UdeA, the UdeA/CODI Grants 2022-52380, 2024-76476 and 2024-76711.
\appendix
\section{Numerical implementation of the rate coefficients}
\label{app:alpha}
This appendix describes how the coefficients $\alpha_k$ and $\alpha_k^{\xi}$ in
Tab.~\ref{tab:alpha-k-all} are computed using \textsc{Mathematica}.
\paragraph{Amplitude and rescaling:}
During reheating the inflaton oscillates in the small-field regime, where
$\rho_\phi=V(\phi_0)=\lambda M_P^{4-k}\phi_0^{k}$. Writing
$\phi(t)=\phi_0\,\chi(\tau)$ with $\tau=\Omega t$ and
$\Omega^2=\lambda M_P^{4-k}\phi_0^{k-2}$, the equation of motion becomes,
\begin{equation}
  \chi''(\tau)+k\,\chi(\tau)^{k-1}=0\,,\qquad \chi(0)=1\,,\ \chi'(0)=0\,.
  \label{eq:app-eom}
\end{equation}
The solution is periodic with $\tilde\omega_k=2\pi/\tilde T_k=\sqrt{k(k-1)}\,\mathfrak{w}_k$, where
\begin{equation}
  \mathfrak{w}_k\equiv\sqrt{\frac{\pi k}{2(k-1)}}\,\frac{\Gamma\!\left(\tfrac12+\tfrac1k\right)}{\Gamma\!\left(\tfrac1k\right)}\,,
\end{equation}
so that the physical frequency is $\omega=m_\phi\,\mathfrak{w}_k$ with
$m_\phi^2=V''(\phi_0)=k(k-1)\,\Omega^2$ [cf.\ Eq.~\eqref{eq:angfrequency}].
\paragraph{Fourier coefficients:} The coefficients entering Eqs.~\eqref{eq:ratephik} and \eqref{ratexi} are
\begin{equation}
  \mathcal{P}^k_n=\frac{1}{\tilde T_k}\int_0^{\tilde T_k}\!d\tau\;\chi^k\,e^{-in\tilde\omega_k\tau}\,,
  \qquad
  \mathcal{T}_n=\frac{1}{\tilde T_k}\int_0^{\tilde T_k}\!d\tau\;\chi\,e^{-in\tilde\omega_k\tau}\,.
\end{equation}
Since they are obtained from Eq.~\eqref{eq:app-eom}, they depend on $k$ only. For even $k$, $\mathcal{P}^k_n$ is non-zero only for even $n$, whereas $\mathcal{T}_n$ is non-zero only for odd $n$, because $\chi(\tau+\tilde T_k/2)=-\chi(\tau)$.
\paragraph{Rate coefficients:} Using  $\rho_\phi=V(\phi_0)$, one has $\omega=\sqrt{k(k-1)}\,\mathfrak{w}_k\,\lambda^{1/k}M_P\,(\rho_\phi/M_P^4)^{\frac{k-2}{2k}}$, and the powers of $\rho_\phi$ in
Eqs.~\eqref{eq:ratephik} and \eqref{ratexi} cancel exactly. The coefficients are therefore pure functions of $k$,
\begin{align}
  \alpha_k^h &= \frac{\sqrt{k(k-1)}\,\mathfrak{w}_k\, \lambda^{1/k}}{4\pi} 
  \sum_{n=1}^{\infty}2n\,\big|\mathcal{P}^k_{2n}\big|^2\,,
  \label{eq:app-alpha}
\end{align}
The remaining columns of Tab.~\ref{tab:alpha-k-all} follow from,
\begin{align}
\alpha_k^S&=\frac{\alpha_k^h}{4}\,, & \alpha_k^\mathcal{G}&=\frac{\alpha_k^h}{2}\,,\nonumber\\
\alpha_k^{\xi_h}&=\alpha_k^h(1-6\xi_h)^2\,, & \alpha_k^{\xi_S}&=\alpha_k^S(1-6\xi_S)^2\,.
\end{align}
\paragraph{Implementation and checks:} For each $k$, Eq.~\eqref{eq:app-eom} is solved with \texttt{NDSolve} over a window longer than one period, and the integrals defining $\mathcal{P}^k_n$ and $\mathcal{T}_n$ are evaluated with \texttt{NIntegrate} over exactly one period. The infinite sum in Eq.~\eqref{eq:app-alpha} is truncated at
$n_{\max}=30$. While $n_{\max}=100$ changes the sums by less than $10^{-9}$ (relative) for $k=\{6,10,20\}$. We performed the following consistency checks: (i) for $k=2$ the code reproduces the analytic values $\mathcal{P}^2_2=1/4$ and $\mathcal{T}_1=1/2$, and (ii) Parseval's theorem~\cite{Arfken2013}: $\sum_{n\ge1}|\mathcal{P}^k_n|^2=\big(\langle\chi^{2k}\rangle-|\mathcal{P}^k_0|^2\big)/2$, is satisfied.
\section{Thermal production rate}
\label{sec:thermal-rate}
Consider the $2$-to-$2$ process,
\begin{align}
a(p_1)+b(p_2)\rightarrow X(p_3)+Y(p_4)\,,
\end{align}
where $a$ and $b$ denote particles in the thermal bath, while $X$ and $Y$ are the DR particles. The standard reaction density for such a process is given by,
\begin{align}\label{eq:gammaT}
\gamma_{ab\rightarrow XY}&\equiv\gamma_{aX}(T)=S_{ab}\, g_a\,g_b
\int\frac{d^3p_1}{(2\pi)^3}\,\frac{d^3p_2}{(2\pi)^3}\,f_a(E_1)\,f_b(E_2)\,\left(\sigma(s)\,v_{\rm M\o l}\right)
\nonumber\\&
=S_{ab}\,\frac{g_a\,g_b\,T}{32\pi^4}\,\int_{s_{\rm min}}^\infty
ds\,\frac{\lambda(s,m_a^2,m_b^2)}{\sqrt{s}}\,\sigma(s)\,K_1\left(\frac{\sqrt{s}}{T}\right)\,,
\end{align}
where,
\begin{align}
    \lambda(s,m_a^2,m_b^2)=[s-(m_a+m_b)^2][s-(m_a-m_b)^2]\,.
\end{align}
Here, $f_i$'s are the Maxwell--Boltzmann distribution for the initial state particles, $\sigma(s)$ is the cross-section for the process at a center of mass (CoM) energy $\sqrt{s}$, and $K_1[...]$ is the modified Bessel function of the second kind of first order. The internal DoFs of the initial state particles are encoded in $g_{a,\,b}$, and the Møller velocity is defined as~\cite{Gondolo:1990dk},
\begin{align}
v_{\text{M\o l}}=\frac{\sqrt{(p_1\cdot p_2)^2-m_a^2\,m_b^2}}{E_1\,E_2}\to\frac{s}{2\,E_1\,E_2}\,,
\end{align}
in the limit $m_{a,b}\to0$, which is appropriate when $\sqrt{s}\gg m_{a,b}$.
\begin{table}[htb!]
\centering
\renewcommand{\arraystretch}{1.5}
\begin{tabular}{l | c c c}
\hline
{\bf Particle} & {\bf Spin} & \boldmath$N_i$ & \boldmath$g_i$ \\
\hline\hline
Higgs doublet (real components)
& $0$
& $4$
& $1$ \\
Quarks (Weyl)
& $1/2$
& $6\times3\times2=36$
& $1$ \\
Charged leptons (Weyl)
& $1/2$
& $3\times2=6$
& $1$ \\
Neutrinos (Weyl)
& $1/2$
& $3$
& $1$ \\
Gluons
& $1$
& $8$
& $2$ \\
$SU(2)_L$ gauge bosons
& $1$
& $3$
& $2$ \\
$U(1)_Y$ gauge boson
& $1$
& $1$
& $2$ \\
\hline
\multicolumn{2}{r}{Total}
& $N_0=4,\;N_{1/2}=45,\;N_1=12$ & \\
\hline
\end{tabular}
\caption{The SM degrees of freedom for $T\gg T_{\rm EW}$ contributing to gravitational DR production. The multiplicity $N_i$ counts independent fields, whereas $g_i$ denotes the number of spin/helicity states per field, without counting its distinct antiparticle separately. }
\label{tab:SM-dof}
\end{table}

The reaction {\it rate} (more precisely, this is the energy-transfer rate density, as the corresponding dimension is: $[M]/\left([L^3]\times [T]\right)$. We are referring this as ``rate" for simplicity), relevant for our discussion, is defined as,
\begin{align}
\mathcal{R}_{aX}(T)&=S_{ab}\,\,g_a\,g_b
\int\frac{d^3p_1}{(2\pi)^3}\,\frac{d^3p_2}{(2\pi)^3}\,f_a(E_1)\,f_b(E_2)\,\left(\sigma\,v_{\rm M\o l}\right)\,(E_1+E_2)\,\\
&=-\frac{\partial\gamma_{aX}(T)}{\partial\beta}\,,
\end{align}
with $\beta=1/T$, and $S_{ab}$ accounts exclusively for identical initial-state particles. From Eq.~\eqref{eq:gammaT} and using
\begin{align}
    -\frac{\partial}{\partial\beta}\left[T\,K_1\left(\frac{\sqrt{s}}{T}\right)\right]=T\sqrt{s}\,K_2\left(\frac{\sqrt{s}}{T}\right)\,,
\end{align}
we obtain
\begin{align}
\mathcal{R}_{aX}(T)&=S_{ab}\,\,\frac{g_a\,g_b\,T}{32\pi^4}\,\int_{s_{\rm min}}^\infty
ds\,\lambda(s,m_a^2,m_b^2)\,\sigma(s)\,K_2\left(\frac{\sqrt{s}}{T}\right)\,.
\end{align}
For massless initial states,
\begin{align}\label{eq:RT}
\mathcal{R}_{aX}(T)&=S_{ab}\,\frac{g_a\,g_b\,T}{32\,\pi^4}\,\int_0^\infty
ds\,s^2\,\sigma(s)\,K_2\left(\frac{\sqrt{s}}{T}\right)\,.
\end{align}
For a real scalar initial state, $S_{ab}=1/2$ and $g_a g_b=1$, while for a massless gauge boson initial state, $S_{ab}=1/2$ and $g_a g_b=4$. For a Weyl fermion-antifermion pair, $S_{ab}=1$ and $g_a g_b=1$, with $\sigma_{\rm Weyl} = 2\sigma_{\rm Dirac}$, since only one helicity configuration annihilates. The total rate $\mathcal{R}_X(T)$ for the processes $\text{SM}\,\text{SM}\to\text{DR}\,\text{DR}$ in the limit of massless initial states, is given by
\begin{align}    \mathcal{R}_X(T)=\sum_{a=0,1/2,1}N_a\,\mathcal{R}_{aX}(T)=4\,\mathcal{R}_{0X}(T)+45\,\mathcal{R}_{1/2X}(T)+12\,\mathcal{R}_{1X}(T)\,,
\end{align}
where $N_a$ denotes the number of each SM species as listed in Tab.~\ref{tab:SM-dof}.
\section{Minimal thermal production cross-sections}
\label{sec:cs}
We follow Ref.~\cite{Choi:1994ax} for the relevant graviton vertices with scalars, fermions and vector bosons, while the massless spin-2 graviton propagator is given by,
\begin{align}
\Pi_{\mu\nu\rho\sigma}(q^2)=\frac{1}{2\,q^2}\,\left(\eta_{\mu\rho}\,\eta_{\nu\sigma}+\eta_{\mu\sigma}\,\eta_{\nu\rho}-\eta_{\mu\nu}\,\eta_{\rho\sigma}
\right)\,,
\end{align}
carrying momentum $q$, in de-Donder gauge. For the gravitational production of massless DR states from the thermal bath, corresponding cross sections for a real scalar final state,
\begin{align}
\sigma_{ab\to SS}(s)=
\frac{s}{960\pi M_P^4}
\begin{dcases}
1, & \text{scalar initial state}, \\[12pt]
1/4, & \text{Weyl fermion initial state}, \\[12pt]
1/2, & \text{massless vector initial state}\,.
\end{dcases}
\end{align}
For a Dirac fermionic final state,
\begin{align}
\sigma_{ab\to\bar\psi\psi}(s)=
\frac{s}{960\,\pi M_P^4}
\begin{dcases}
1, & \text{scalar initial state}, \\[12pt]
3/2, & \text{Weyl fermion initial state}, \\[12pt]
3, & \text{massless vector initial state}\,,
\end{dcases}
\end{align}
while for an exactly massless vector,
\begin{align}
\sigma_{ab\to VV}(s)=
\frac{s}{480\,\pi M_P^4}
\begin{dcases}
1, & \text{scalar initial state}, \\[12pt]
3/2\,, & \text{Weyl fermion initial state}, \\[12pt]
3\,, & \text{massless vector initial state}\,.
\end{dcases}
\end{align}
For spin-2 DR candidate, one can not avoid the $t$- and $u$-channel pair-production apart from the s-channel graviton mediation. In this case, following~\cite{Ghiglieri:2024ghm} we obtain,
\begin{align}
&\sigma_{ab\to\mathcal{G}\mathcal{G}}(s)=
\frac{s}{480\,\pi\,M_P^4}
\begin{dcases}
1, & \text{scalar initial state}\,, \\[12pt]
3/2\,, & \text{Weyl fermion initial state}\,, \\[12pt]
3\,, & \text{massless vector initial state}\,.
\end{dcases}
\end{align}
The cross sections are averaged over physical initial-state polarizations and include the corresponding symmetry factors. Using Eq.~\eqref{eq:RT}, the total thermal production rate can be parametrized as
\begin{align}\label{eq:RX_rate}
\mathcal{R}_X(T)=C_X\,\frac{T^9}{M_P^4},
\end{align}
where, after summing over all relativistic SM DoFs,
\begin{equation}\nonumber
    C_X =
    \begin{dcases}
        \dfrac{101}{20\pi^5}
        \simeq 1.65\times10^{-2},
        & \text{real scalar DR}, \\[12pt]
        \dfrac{283}{10\pi^5}
        \simeq 9.25\times10^{-2},
        & \text{Dirac fermion DR}, \\[12pt]
        \dfrac{283}{5\pi^5}
        \simeq 1.85\times10^{-1},
        & \text{massless vector DR}, \\[12pt]
        \dfrac{283}{5\pi^5}
        \simeq 1.85\times10^{-1},
        & \text{spin-2 DR}.
    \end{dcases}
\end{equation}
Note that, $C_{\mathcal G}=C_V=2\,C_{\rm Dirac}$.
\section{Gravitational production from inflaton condensate scattering}
\label{sec:condensate}
To obtain the graviton production rate from inflaton scattering, we treat the inflaton as a classical homogeneous condensate, and follow the formalism developed in Refs.~\cite{Mambrini:2021zpp,Clery:2021bwz,Wang:2026ule}. Since we consider an even inflaton potential, only even Fourier harmonics of the potential and kinetic energy densities are nonvanishing. The four-momentum associated with the $n$th harmonic of the inflaton condensate is given by
\begin{equation}
    p_n^\mu=(E_n,\boldsymbol{0}), \qquad E_n=n\omega, \qquad n=2,4,6,\ldots,
\end{equation}
where $\omega$ is the frequency of oscillations of the inflaton field. Denoting the four-momenta of the two outgoing gravitons by $p_3$ and $p_4$, we have
\begin{equation}
    p_n=p_3+p_4,  \qquad s\equiv p_n^2=(n\omega)^2,   \qquad p_3^2=p_4^2=0,
\end{equation}
and consequently,
\begin{equation}
    p_3\cdot p_4=\frac{s}{2}, \qquad p_n\cdot p_3=p_n\cdot p_4=\frac{s}{2}.
\end{equation}
For convenience, we also introduce the four-vector
\begin{equation}
    u^\mu\equiv\frac{p_n^\mu}{\sqrt{s}} =(1,\boldsymbol{0}), \qquad u^\mu u_\mu=1.
\end{equation}

Following Sec.~\ref{sec:reheating}, the potential and kinetic energy densities of the inflaton condensate can be expanded in Fourier modes as
\begin{align}
    V(\phi(t))  &= \rho_\phi \sum_{n\in 2\mathbb{Z}} \mathcal{P}_n^{(k)}e^{-in\omega t},
    \label{eq:app_potential_fourier}\\
    K_\phi(t)\equiv\frac{1}{2}\dot{\phi}^{\,2} &= \rho_\phi \sum_{n\in 2\mathbb{Z}}
    \mathcal{K}_n^{(k)}e^{-in\omega t}.
    \label{eq:app_kinetic_fourier}
\end{align}
Neglecting the expansion of the Universe over a single oscillation, the total energy density of the inflaton condensate, $\rho_\phi=K_\phi+V(\phi)$, is approximately constant. It then follows that
\begin{equation}
    \sum_{n\in 2\mathbb{Z}}\left(\mathcal{K}_n^{(k)}+\mathcal{P}_n^{(k)}\right)e^{-in\omega t}=1.
\end{equation}
Matching the Fourier coefficients on both sides, we obtain
\begin{equation}
    \mathcal{K}_n^{(k)}+\mathcal{P}_n^{(k)}=\delta_{n0},
\end{equation}
which implies, for every nonzero even harmonic,
\begin{equation}
    \mathcal{K}_n^{(k)}=-\mathcal{P}_n^{(k)}. \label{eq:app_KV_relation}
\end{equation}

For instance, in the case of a quadratic inflaton potential, $V(\phi)=m_\phi^2\phi^2/2$, with
$\phi(t)=\phi_0\cos(m_\phi t)$, one obtains
\begin{align}
    V(\phi(t)) &=\rho_\phi\left[\frac{1}{2}+\frac{1}{4}e^{2im_\phi t}+\frac{1}{4}e^{-2im_\phi t}\right],\\
    K_\phi(t) &=\rho_\phi\left[\frac{1}{2}-\frac{1}{4}e^{2im_\phi t}-\frac{1}{4}e^{-2im_\phi t}
    \right].
\end{align}
Hence,
$\mathcal{P}_0^{(2)}=\mathcal{K}_0^{(2)}=1/2$ and $\mathcal{P}_{\pm2}^{(2)} =-\mathcal{K}_{\pm2}^{(2)}=1/4$, while all higher harmonics vanish.

The energy-momentum tensor of the inflaton field is given by
\begin{equation}
    T_\phi^{\mu\nu}=\partial^\mu\phi\,\partial^\nu\phi-
    \eta^{\mu\nu}\left[\frac{1}{2}\partial_\alpha\phi\partial^\alpha\phi-V(\phi)\right].
\end{equation}
For a homogeneous inflaton condensate, $\phi=\phi(t)$, it reduces to
\begin{equation}
    T_\phi^{\mu\nu}(t) = 2K_\phi(t)u^\mu u^\nu -
    \eta^{\mu\nu} \left[K_\phi(t)-V(\phi(t))\right].
\end{equation}
Expanding the energy-momentum tensor in Fourier modes,
\begin{equation}
    T_\phi^{\mu\nu}(t)=\sum_{n\in 2\mathbb{Z}} T_{\phi,n}^{\mu\nu}\,e^{-in\omega t},
\end{equation}
and using Eqs.~\eqref{eq:app_potential_fourier} and \eqref{eq:app_kinetic_fourier}, we obtain
\begin{equation}
    T_{\phi,n}^{\mu\nu} =\rho_\phi\left[2\mathcal{K}_n^{(k)}u^\mu u^\nu-\eta^{\mu\nu}
        \left(\mathcal{K}_n^{(k)}-\mathcal{P}_n^{(k)}\right)\right].
    \label{eq:app_Tphi_fourier}
\end{equation}
Making use of Eq.~\eqref{eq:app_KV_relation}, the energy-momentum tensor associated with each nonzero harmonic can be written as
\begin{equation}
    T_{\phi,n}^{\mu\nu} = 2\rho_\phi\mathcal{P}_n^{(k)}\left(\eta^{\mu\nu}-u^\mu u^\nu\right).
    \label{eq:app_Tphi_condensate}
\end{equation}
Notice that $p_{n,\mu}T_{\phi,n}^{\mu\nu}=0$, as required by energy-momentum conservation.

For graviton pair production from the inflaton condensate, both the $s$-channel graviton-mediated process and the four-point inflaton-graviton contact interaction contribute at the same perturbative order, $\mathcal{O}(M_P^{-2})$, at the amplitude level. The total amplitude can therefore be written as
\begin{equation}
    \mathcal{M}_n^{\phi \mathcal{G}} = \mathcal{M}_{s,n}^{\phi \mathcal{G}} + \mathcal{M}_{c,n}^{\phi \mathcal{G}},
    \label{eq:app_total_amplitude}
\end{equation}

The $s$-channel graviton-mediated amplitude is given by
\begin{equation}
    \mathcal{M}_{s,n}^{\phi \mathcal{G}}=\frac{\kappa^2}{2}T_{\phi,n}^{\mu\nu} \Pi_{\mu\nu\rho\sigma}(p_n)\mathcal{V}^{\rho\sigma;\alpha\beta;\gamma\delta}(p_n,-p_3,-p_4)\times\epsilon_{\alpha\beta}^{\lambda *}(p_3)\epsilon_{\gamma\delta}^{\lambda' *}(p_4),
    \label{eq:app_schannel_amplitude}
\end{equation}
where $\kappa=2/M_P$, $i\kappa\mathcal{V}^{\rho\sigma;\alpha\beta;\gamma\delta}$ denotes the three-graviton vertex with all momenta incoming, following Ref.~\cite{Choi:1994ax}, and $\epsilon_{\mu\nu}^{\lambda}(p)$ denotes the polarization tensor of an outgoing graviton with momentum $p$ and polarization $\lambda$. The graviton propagator in the de Donder gauge is given by
\begin{equation}
    \Pi_{\mu\nu\rho\sigma}(p_n)=
    \frac{\eta_{\mu\rho}\eta_{\nu\sigma}+\eta_{\mu\sigma}\eta_{\nu\rho}-\eta_{\mu\nu}\eta_{\rho\sigma}}{2s},
\end{equation}
as defined in Appendix~\ref{sec:cs}.

Introducing the trace-reversed energy-momentum tensor,
\begin{equation}
    \overline{T}_{\phi,n}^{\mu\nu}=T_{\phi,n}^{\mu\nu}-\frac{1}{2}\eta^{\mu\nu}T_{\phi,n},
\end{equation}
where
\begin{equation}
    T_{\phi,n}\equiv\eta_{\mu\nu}T_{\phi,n}^{\mu\nu}=\rho_\phi
    \left(-2\mathcal{K}_n^{(k)}+4\mathcal{P}_n^{(k)}\right),
\end{equation}
Eq.~\eqref{eq:app_Tphi_fourier} yields
\begin{equation}
    \overline{T}_{\phi,n}^{\mu\nu} = \rho_\phi
    \left[2\mathcal{K}_n^{(k)}u^\mu u^\nu-\mathcal{P}_n^{(k)}\eta^{\mu\nu}\right].
\end{equation}
Consequently, Eq.~\eqref{eq:app_schannel_amplitude} becomes
\begin{equation}
    \mathcal{M}_{s,n}^{\phi \mathcal{G}}=
    \frac{\kappa^2}{2s} \overline{T}_{\phi,n\,\rho\sigma} \mathcal{V}^{\rho\sigma;\alpha\beta;\gamma\delta}(p_n,-p_3,-p_4) \epsilon_{\alpha\beta}^{\lambda *}(p_3) \epsilon_{\gamma\delta}^{\lambda' *}(p_4).
\end{equation}
Evaluating the contraction of the three-graviton vertex with the condensate energy-momentum tensor and the transverse-traceless polarization tensors, we obtain
\begin{equation}
    \mathcal{M}_{s,n}^{\phi \mathcal{G}} = \frac{\rho_\phi}{M_P^2}
    \left(2\mathcal{K}_n^{(k)} -\mathcal{P}_n^{(k)}
    \right) \epsilon_{\mu\nu}^{\lambda *}(p_3) \epsilon^{\lambda' *\mu\nu}(p_4).
\end{equation}
Using Eq.~\eqref{eq:app_KV_relation}, the $s$-channel amplitude reduces to
\begin{equation}
    \mathcal{M}_{s,n}^{\phi \mathcal{G}}  = -\frac{3\rho_\phi}{M_P^2}
    \mathcal{P}_n^{(k)} \epsilon_{\mu\nu}^{\lambda *}(p_3) \epsilon^{\lambda' *\mu\nu}(p_4).
    \label{eq:app_schannel_final}
\end{equation}

Adapting the four-point scalar-graviton vertex of Ref.~\cite{Choi:1994ax} to the classical homogeneous inflaton condensate, the contact amplitude associated with the $n$th harmonic can be expressed as
\begin{equation}
    i\mathcal{M}_{c,n}^{\phi \mathcal{G}}  =   V_{c,n}^{\mu\nu\alpha\beta}
    \epsilon_{\mu\nu}^{\lambda *}(p_3) \epsilon_{\alpha\beta}^{\lambda' *}(p_4)\,,
    \label{eq:app_contact_amplitude}
\end{equation}
where
\begin{equation}
    V_{c,n}^{\mu\nu\alpha\beta} =\frac{i\kappa^2}{4}
    \left[\rho_\phi\left(\mathcal{K}_n^{(k)}-\mathcal{P}_n^{(k)}\right) A^{\mu\nu\alpha\beta} +B_n^{\mu\nu\alpha\beta}\right]\,,
    \label{eq:app_contact_vertex}
\end{equation}
with
\begin{align}
    A^{\mu\nu\alpha\beta}&=\eta^{\mu\nu}\eta^{\alpha\beta}
    -\eta^{\mu\alpha}\eta^{\nu\beta}-\eta^{\mu\beta}\eta^{\nu\alpha},
    \\
    B_n^{\mu\nu\alpha\beta}&=\eta^{\nu\alpha}S_n^{\mu\beta}
    +\eta^{\mu\beta}S_n^{\nu\alpha}+\eta^{\mu\alpha}S_n^{\nu\beta} +\eta^{\nu\beta}S_n^{\mu\alpha}
    -\eta^{\mu\nu}S_n^{\alpha\beta} -\eta^{\alpha\beta}S_n^{\mu\nu},\\
    S_n^{\mu\nu} &= 2\rho_\phi\mathcal{K}_n^{(k)}u^\mu u^\nu\,.
\end{align}
Here, $S_n^{\mu\nu}$ corresponds to the $n$th Fourier coefficient of $\partial^\mu\phi\,\partial^\nu\phi$ for the homogeneous inflaton condensate. Since the polarization tensors of the outgoing gravitons satisfy $u^\mu\epsilon_{\mu\nu}^{\lambda}=0$ and $\eta^{\mu\nu}\epsilon_{\mu\nu}^{\lambda}=0$, we find
\begin{align}
    B_n^{\mu\nu\alpha\beta} \epsilon_{\mu\nu}^{\lambda *}(p_3) \epsilon_{\alpha\beta}^{\lambda' *}(p_4)&=0,\qquad A^{\mu\nu\alpha\beta} \epsilon_{\mu\nu}^{\lambda *}(p_3) \epsilon_{\alpha\beta}^{\lambda' *}(p_4) =-2\epsilon_{\mu\nu}^{\lambda *}(p_3)\epsilon^{\lambda' *\mu\nu}(p_4)\,.
\end{align}
Consequently, the contact amplitude reduces to
\begin{equation}
    \mathcal{M}_{c,n}^{\phi \mathcal{G}}  = -\frac{2\rho_\phi}{M_P^2}
    \left(\mathcal{K}_n^{(k)} -\mathcal{P}_n^{(k)}\right)
    \epsilon_{\mu\nu}^{\lambda *}(p_3)\epsilon^{\lambda' *\mu\nu}(p_4).
\end{equation}
Making use of Eq.~\eqref{eq:app_KV_relation}, we obtain
\begin{equation}
    \mathcal{M}_{c,n}^{\phi \mathcal{G}}= \frac{4\rho_\phi}{M_P^2}
    \mathcal{P}_n^{(k)}\epsilon_{\mu\nu}^{\lambda *}(p_3) \epsilon^{\lambda' *\mu\nu}(p_4).
    \label{eq:app_contact_final}
\end{equation}

Combining Eqs.~\eqref{eq:app_schannel_final} and \eqref{eq:app_contact_final}, the total amplitude
is therefore given by
\begin{equation}
    \mathcal{M}_n^{\phi \mathcal{G}} = \frac{\rho_\phi}{M_P^2}
    \mathcal{P}_n^{(k)}\epsilon_{\mu\nu}^{\lambda *}(p_3) \epsilon^{\lambda' *\mu\nu}(p_4).
    \label{eq:app_total_amplitude_final}
\end{equation}
Notice that the $s$-channel and contact amplitudes have opposite signs, leading to destructive interference. To compute the squared amplitude, we sum over the two physical polarizations of each outgoing graviton. Introducing the transverse tensor
\begin{equation}
    \Theta_{\mu\nu} = -\eta_{\mu\nu} + \frac{p_{3\mu}p_{4\nu}+p_{4\mu}p_{3\nu}}{p_3\cdot p_4},
\end{equation}
the graviton polarization sum can be expressed as
\begin{equation}
    \mathcal{P}_{\mu\nu,\rho\sigma}^{\rm TT} \equiv
    \sum_\lambda\epsilon_{\mu\nu}^{\lambda}\epsilon_{\rho\sigma}^{\lambda *}=
    \frac{1}{2}\left(\Theta_{\mu\rho}\Theta_{\nu\sigma}+\Theta_{\mu\sigma}\Theta_{\nu\rho}-\Theta_{\mu\nu}\Theta_{\rho\sigma}\right).
    \label{eq:app_polarization_sum}
\end{equation}
The transverse-traceless projector satisfies
\begin{equation}
    \mathcal{P}_{\mu\nu,\rho\sigma}^{\rm TT} \mathcal{P}_{\rm TT}^{\mu\nu,\rho\sigma}=2,
\end{equation}
which implies
\begin{equation}
    \sum_{\lambda,\lambda'}
    \left|\epsilon_{\mu\nu}^{\lambda *}(p_3)\epsilon^{\lambda' *\mu\nu}(p_4)\right|^2=2.
    \label{eq:app_polarization_contraction}
\end{equation}
Using Eqs.~\eqref{eq:app_schannel_final}, \eqref{eq:app_contact_final}, and \eqref{eq:app_polarization_contraction}, the individual contributions to the polarization-summed
squared amplitude are found to be
\begin{align}
    \sum_{\lambda,\lambda'}\left|\mathcal{M}_{s,n}^{\phi \mathcal{G}}\right|^2 &=
    \frac{18\rho_\phi^2}{M_P^4} \left|\mathcal{P}_n^{(k)}\right|^2,\\
    \sum_{\lambda,\lambda'} \left|\mathcal{M}_{c,n}^{\phi \mathcal{G}}\right|^2 &=
    \frac{32\rho_\phi^2}{M_P^4}\left|\mathcal{P}_n^{(k)}\right|^2,\\
    \sum_{\lambda,\lambda'}2\,{\rm Re}
    \left[\mathcal{M}_{s,n}^{\phi \mathcal{G}}\left(\mathcal{M}_{c,n}^{\phi \mathcal{G}}\right)^*\right]
    &=-\frac{48\rho_\phi^2}{M_P^4}\left|\mathcal{P}_n^{(k)}\right|^2.
\end{align}
Taking both contributions and their interference into account, we obtain
\begin{align}
    \left|\overline{\mathcal{M}}_n^{\phi \mathcal{G}}\right|^2&\equiv
    \sum_{\lambda,\lambda'}\left|\mathcal{M}_n^{\phi \mathcal{G}}\right|^2=
    \frac{\rho_\phi^2}{M_P^4}\left|\mathcal{P}_n^{(k)}\right|^2 \left(18+32-48\right) =\frac{2\rho_\phi^2}{M_P^4} \left|\mathcal{P}_n^{(k)}\right|^2,
    \label{eq:app_graviton_amplitude_squared}
\end{align}
in agreement with Ref.~\cite{Wang:2026ule}. Here, the overline denotes the sum over the final-state polarizations, with no initial-state spin average.

The energy-transfer rate density associated with graviton production from the inflaton condensate is given by
\begin{align}
    \mathcal{R}_\phi^G  &= \frac{1}{2!}
    \sum_{\substack{n\geq 2\\ n\,{\rm even}}}\int \frac{d^3p_3}{(2\pi)^3 2E_3} \frac{d^3p_4}{(2\pi)^3 2E_4} (2\pi)^4 \delta^{(4)}(p_n-p_3-p_4)(E_3+E_4) \left|\overline{\mathcal{M}}_n^{\phi \mathcal{G}}\right|^2,
    \label{eq:app_energy_transfer}
\end{align}
where the factor $1/2!$ accounts for the identical gravitons in the final state. We neglect Bose enhancement and inverse processes. Using $E_3+E_4=E_n=n\omega$, we obtain
\begin{equation}
    \mathcal{R}_\phi^G  = \frac{1}{16\pi} \sum_{\substack{n\geq 2\\ n\,{\rm even}}} n\omega
    \left|\overline{\mathcal{M}}_n^{\phi \mathcal{G}}\right|^2.
\end{equation}
Substituting Eq.~\eqref{eq:app_graviton_amplitude_squared}, the production rate becomes
\begin{equation}
    \mathcal{R}_\phi^G = \frac{\rho_\phi^2}{8\pi M_P^4} \sum_{\substack{n\geq 2\\ n\,{\rm even}}}
    n\omega \left|\mathcal{P}_n^{(k)}\right|^2.
\end{equation}
Relabelling the summation index, we finally obtain
\begin{equation}
    \mathcal{R}_\phi^G = \frac{\rho_\phi^2}{8\pi M_P^4}
    \sum_{n=1}^{\infty} (2n\omega) \left|\mathcal{P}_{2n}^{(k)}\right|^2,
    \label{eq:app_graviton_production_rate}
\end{equation}
which corresponds to the production rate reported in Eq.~\eqref{eq:rate-inf-grav}.
Comparing with the production rate of a massless minimally coupled real scalar, Eq.~\eqref{eq:rate-inf-min}, we find
\begin{equation}
    \mathcal{R}_\phi^G=2\mathcal{R}_\phi^S.
\end{equation}
This relative factor of two can also be understood from the fact that each of the two physical graviton polarizations obeys the same mode equation as a massless minimally coupled scalar in an FLRW background, for identical vacuum initial conditions. Consequently, the corresponding rate coefficients satisfy: $\alpha_k^\mathcal{G}=2\,\alpha_k^S=\alpha_k^h/2$.
\section{Details of inflationary PGW spectrum}
\label{sec:pgw}
The present day GW background is described by its energy density per logarithmic interval in comoving wavenumber,
\begin{align}
& \Omega_{\rm GW}(a,\,\mathbb{K})\equiv \frac{1}{\rho_c}\frac{d\rho_{\rm GW}}{d\ln\mathbb{K}}\,, &
\rho_c=3H^2M_P^2\,.
\end{align}
This quantity measures the fraction of the critical energy density stored in gravitational waves at a given scale $\mathbb{K}$. For primordial tensor fluctuations, it can be expressed as
\begin{equation}
\Omega_{\rm GW}(a,\,\mathbb{K})=\frac{1}{12}\left(\frac{\mathbb{K}}{aH}\right)^2
\mathcal{P}_{T,\rm prim}(\mathbb{K})\,\mathcal{T}(a,\,\mathbb{K})\,,
\end{equation}
where \(\mathcal{P}_{T,\rm prim}\) is the primordial tensor power spectrum generated in the early universe, and \(\mathcal{T}(a,\,\mathbb{K})\) encodes the subsequent cosmological evolution after horizon reentry. The primordial tensor spectrum is parameterized as,
\begin{equation}
\mathcal{P}_{T,\rm prim}(\mathbb{K})=
r\,\mathcal{P}_\zeta(\mathbb{K}_\star)
\left(\frac{\mathbb{K}}{\mathbb{K}_\star}\right)^{n_T}\,,
\end{equation}
where the scalar amplitude is \(\mathcal{P}_\zeta(\mathbb{K}_\star)\simeq 2.1\times10^{-9}\) and \(r\) is the tensor-to-scalar ratio. Since the observational bound \(r<0.036\) implies a negligible tensor tilt (\(n_T\simeq-r/8\)), we take \(n_T=0\), corresponding to an approximately scale-invariant primordial spectrum. The transfer function is defined as,
\begin{equation}
\mathcal{T}(a,\,\mathbb{K})=\frac12\left(\frac{a_{\rm hc}}{a}\right)^2\,,
\end{equation}
where $a_{\rm hc}$ is the scale factor at horizon crossing, determined by
\begin{equation}
a_{\rm hc}\,H(a_{\rm hc})=\mathbb{K}\,.
\end{equation}
Using this, the present GW abundance becomes,
\begin{equation}
\Omega_{\rm GW}(a_0,\,\mathbb{K})=
\frac{1}{24}
\left(\frac{\mathbb{K}}{a_0\,H_0}\right)^2
\mathcal{P}_{T,\rm prim}(\mathbb{K})
\left(\frac{a_{\rm hc}}{a_0}\right)^2\,.
\end{equation}
Depending on the epoch of
horizon re-entry for the perturbations, one can obtain the full GW spectral energy density as,
\begin{align}
\Omega_{\rm GW}(a_0,\mathbb{K})\simeq &
\ \Omega_\gamma^{(0)}
\frac{\mathcal{P}_{T,\rm prim}(\mathbb{K})}{24}
\frac{g_*(T_{\rm hc})}{2}
\left(\frac{g_{*s}(T_0)}{g_{*s}(T_{\rm hc})}\right)^{4/3}
\nonumber\\
&\times
\begin{dcases}
\frac{g_*(T_{\rm rh})}{g_*(T_{\rm hc})}
\left(\frac{g_{*s}(T_{\rm hc})}{g_{*s}(T_{\rm rh})}\right)^{4/3}
\left(\frac{a_{\rm rh}}{a_{\rm hc}}\right)^{\frac{2(k-4)}{k+2}},
& \aend<a_{\rm hc}\le a_{\rm rh}\,,\\[12pt]
1,
& a_{\rm rh}\le a_{\rm hc}\le a_{\rm eq}\,,
\end{dcases}
\end{align}
where $\Omega_\gamma^{(0)}=2.47\times10^{-5}h^{-2}$ is the present photon density fraction. The observed GW frequency today corresponding to a mode that reentered at $a_{\rm hc}$ is given by,
\begin{align}
f(a_{\rm hc})=\frac{\mathbb{K}}{2\pi a_0}=\mathcal{F}(g_*,g_{*s})\,T_0\,\sqrt{\frac{\Hend\,h_r}{M_P}}
\times
\begin{dcases}
\left(\frac{a_{\rm rh}}{a_{\rm hc}}\right)^{\frac{2(k-1)}{k+2}},
& \aend<a_{\rm hc}\le a_{\rm rh}\,,\\[12pt]
\frac{a_{\rm rh}}{a_{\rm hc}},
& a_{\rm rh}\le a_{\rm hc}\le a_{\rm eq}\,,
\end{dcases}
\end{align}
with
\begin{align}
& h_r\equiv \frac{H(a_{\rm rh})}{\Hend}\,, & \mathcal{F}(\gs,\,\gss)=\frac16 \sqrt{\frac{\gs(\Trh)}{10}} \left(\frac{\gss(T_0)}{\gss(\Trh)}\right)^\frac13\,\left(\frac{90}{\pi^2\,\gs(\Trh)}\right)^{1/4}\,.
\end{align}
Expressed in frequency space, the GW spectrum becomes~\cite{Giovannini:1998bp,Giovannini:1999bh,Riazuelo:2000fc,Seto:2003kc,Boyle:2007zx,Stewart:2007fu,Li:2021htg,Artymowski:2017pua,Caprini:2018mtu,Bettoni:2018pbl,Figueroa:2019paj,Opferkuch:2019zbd,Bernal:2020ywq,Ghoshal:2022ruy,Caldwell:2022qsj,Gouttenoire:2021jhk,Haque:2021dha,Maity:2024cpq},
\begin{align}\label{eq:pgw1}
\Omega_{\rm GW}(f)\simeq &
\ \Omega_\gamma^{(0)}
\frac{\mathcal{P}_{T,\rm prim}}{24}
\frac{g_*(T_{\rm hc})}{2}
\left(\frac{g_{*s}(T_0)}{g_{*s}(T_{\rm hc})}\right)^{4/3}
\nonumber\\
&\times
\begin{dcases}
\frac{g_*(T_{\rm rh})}{g_*(T_{\rm hc})}
\left(\frac{g_{*s}(T_{\rm hc})}{g_{*s}(T_{\rm rh})}\right)^{4/3}
\left(\frac{f}{f_{\rm rh}}\right)^{\frac{k-4}{k-1}},
& f_{\rm rh}\le f<f_{\rm max}\,,\\[12pt]
1,
& f_{\rm eq}\le f\le f_{\rm rh}\,,
\end{dcases}
\end{align}
where
\begin{equation}\label{eq:frh}
f_{\rm rh}=
\mathcal{F}(g_*,g_{*s})
T_0\,\sqrt{\frac{\Hend\,h_r}{M_P}}\,,
\end{equation}
and the highest observable primordial frequency is
\begin{equation}
f_{\rm max}=f(\aend)=
\frac{\Hend}{2\pi}\frac{\aend}{a_0}\,.
\end{equation}
\bibliography{Bibliography}
\bibliographystyle{JHEP}
\end{document}